\documentclass[a4paper,11pt]{article}
\usepackage{graphicx} 
\usepackage{xcolor}
\usepackage{longtable}
\usepackage{booktabs}
\usepackage{caption}
\usepackage{subcaption}
\usepackage{comment}
\usepackage{float}
\usepackage{makecell}
\usepackage{csquotes}
\usepackage{amsthm,amssymb,amsfonts,amscd,amsmath,mathtools}
\usepackage{stmaryrd}
\usepackage{tikz}
\usepackage{tikzpeople}
\usetikzlibrary{positioning,arrows.meta,shapes.geometric} 
\usepackage{natbib}
\usepackage{hyperref}
\usepackage{xspace}
\usepackage{microtype}
\usepackage{enumerate}
\usepackage{authblk}

\newcommand{\pMS}{\texttt{pMS}\xspace}

\definecolor{myblue}{rgb}{0,0,0.6}
\hypersetup{pdftitle={Supervised and Unsupervised analysis of Student Academic Performance from Moodle Activity Logs},  pdfauthor={Monforte, Quetti},    pdffitwindow=true,
   colorlinks=true, linkcolor=myblue,  citecolor=myblue, filecolor=myblue,   urlcolor=myblue,
   bookmarksopen=true}

\title{Supervised and Unsupervised analysis of Student Academic Performance from Moodle Activity Logs}
\author[1]{Armando Maria Monforte}
\author[1]{Federico Maria Quetti}
\author[2]{Silvia Figini}
\author[3]{Rolf Krause}
\author[4]{Nicolas Rothen}
\affil[1]{Department of Mathematics, University of Pavia, Pavia, Italy}
\affil[2]{Department of Political and Social Sciences, University of Pavia, Pavia, Italy}
\affil[3]{King Abdullah University of Science and Technology, Thuwal, Saudi Arabia}
\affil[4]{Faculty of Psychology, UniDistance Suisse, Brig, Switzerland}
\date{\today}

\begin{document}

\maketitle
\begingroup
\renewcommand{\thefootnote}{}
\footnotetext{Emails: \href{mailto:armandomaria.monforte01@universitadipavia.it}{armandomaria.monforte01@universitadipavia.it}; \href{mailto:federicomaria.quetti01@universitadipavia.it}{federicomaria.quetti01@universitadipavia.it}.}
\endgroup

\section*{Abstract}
Monitoring students’ performance is a ubiquitous task faced by educational institutions. In the context of e-learning, students' activity data 
can provide quantitative insights for performance prediction and to 
uncover latent behavioral patterns.
This work analyzes digital traces captured on the Moodle platform by FernUni Schweiz, comprising of the learning activities performed by its students. Their behaviors are related with the records of their corresponding exam performance, across a diverse set of faculties and courses.
On the one hand, 
predictive modeling 
on students' exam outcomes and grades is performed based on their platform activity, comparing different supervised learning methods. On the other hand, clustering is applied on the behavioral data itself to uncover profiles of similar engagement patterns in unsupervised fashion. Further, the presence of a relationship between emerging patterns and the associated academic outcome at the individual level is assessed. 
Overall, this study highlights the advantages and challenges of leveraging online activity data to understand student learning behaviors, particularly in relation to their academic trajectories, paving the way for data-driven academic interventions.

\section{Introduction}
During the last decade, higher education institutions worldwide have introduced and expanded the use of online learning environments, a process significantly accelerated by the COVID-19 pandemic \cite{alturki2021application, Costello2013Moodle}. The rapid transition to remote as well as blended teaching modalities has reshaped the landscape of learning, enabling more continuous forms of student engagement through different forms of content such as lecture notes, videos, posts, and flexible collective interaction, e.g. comments or forum Q\&As.
In parallel, recent advances in educational technologies have contributed to a broader shift towards student-centered learning, as digital platforms provide personalized and on-demand learning resources, aimed at supporting students in their exam preparation and in managing their learning trajectories more effectively \cite{gamage2022systematic, papadakis2018evaluating, sanchez2024learning}.
As a consequence, these developments have opened new opportunities for monitoring student performance and supporting institutional efforts to promote academic success \cite{zabolotniaia2020use}.

Platforms such as Moodle Learning Management System (LMS) \cite{dougiamas2003moodle} provide a widely adopted digital learning environment used in universities worldwide \cite{ziraba2020adoption}. These systems facilitate students’ access to course materials, group activities, and classroom interactions, while also enabling instructors to efficiently manage educational activities such as quizzes, assignments, examinations, and other assessment tasks. As a result, Moodle has become an integral component of contemporary blended and online learning ecosystems \cite{zabolotniaia2020use}.
Importantly, LMS platforms like Moodle keep record of fine-grained traces of student interactions with learning resources, assessments, and peers. This richness of data creates opportunities to better understand and optimize learning processes through the analysis of learners and their context: digital traces can be leveraged to characterize student behavior and
predict 
academic performance, supporting pedagogical and institutional decision-making \cite{baradwaj2012mining, hooshyar2019mining, 
kotsiantis2004predicting,
mohamad2013educational, murad2018recommendation, okike2020educational, orevski2019comparative}.

In fully online (telematic) institutions, where teaching and learning activities are conducted entirely remotely, digital learning platforms are essential to the learning environment, and their recent refinement has further contributed to improving the overall learning process. This work is framed by this context, with a focus on the FernUni Schweiz (UniDistance Suisse) learning ecosystem as a paradigm for online higher education in Switzerland \cite{bachmann2005learning}.
FernUni university is the leading official institution for university-level distance learning in Switzerland, totaling more than 2600 enrolled students and 15 study programs across the faculties of Psychology, Law, Economics, History and Mathematics.
A defining characteristic of higher education in Switzerland is its highly structured and high-stakes assessment system: a 1 to 6 numerical grading scale is used, where 6 is the highest possible grade, and the minimum passing grade is set to 4. 
Moreover, unlike other countries where exams can be undertaken multiple times if failed, in the vast majority of Swiss universities (including FernUni Schweiz) three attempts are allowed at most for students to pass a specific exam or module. If a student fails on their third attempt, they are excluded from the specific degree program nationwide.

Thus, 
predicting 
whether a student will pass or fail a module before undertaking the exam allows instructors and academic advisors to intervene proactively, a task that has attracted substantial interest in the educational data mining (EDM) community. In the literature, several machine learning methods have been applied for the classification of at-risk students as well as grade prediction. Examples are (but not limited to) linear \cite{thi2021using} and logistic regression \cite{conijn2016predicting}, decision trees \cite{maraza2021predictive, nuankaew2019dropout}, ensemble models \cite{evangelista2021hybrid, saragih2025predicting, spiridon2025systematic}, with some works comparing the performances of multiple algorithms \cite{brahim2022predicting, conijn2016influence, dutt2019can, gaftandzhieva2022exploring,
imran2019student, kaensar2023analysis, kondo2017early, sathe2021comparative, suleiman2022institutional, tamada2022predicting}. At the same time, grouping students by their engagement profiles (without any a priori label) can surface latent behavioural archetypes and inform the institution towards the design of personalised learning pathways
(see \cite{katsaris2021adaptive} for a review). 

In this work, the task of identifying at-risk students of FernUni, thus in the context of Swiss higher education, is assessed from a data-driven perspective. 
The research objective lies in assessing which model performs better in signaling as many as possible, by maximizing recall (misclassify the least amount of at-risk students): this task is the hallmark of early warning systems and intervention strategies aimed at preventing dropout. 
As such, the implemented models for classification incorporate synthetic data oversampled from the minority class using SMOTE \cite{chawla2002smote}.
The goal of improving model recall on the minority class makes the adoption of class balancing strategies necessary, due to the highly unbalanced nature of the dataset regarding the pass/fail performances of students \cite{althaqafi2025enhancing}.
While classification of these students is the main goal of the study, the task of regression on final grades is  also considered. Such learning task provides a more fine-grained and inherently more challenging perspective on student performance 
prediction
, due to the limited nature of the signal from data: few behavioral features are available to predict a highly skewed target distribution.
For both supervised tasks a benchmark model is implemented (linear regressor or logistic classifier, respectively), and also the more flexible ensemble algorithms of Random Forest and XGBoost. Complementing the classification and regression results, an assessment of the most relevant features in each model employed is provided,  aiding the interpretation of results in terms of which behavioral features are associated with specific outcomes \cite{guo2022identifying}. Results show that the linear models are better in the recall classification metric, while ensemble models prioritize overall accuracy. In the regression task, ensemble models provide a larger proportion of explained variance, at the cost of higher degree of overfitting. 

Parallel to the supervised analysis, unsupervised learning techniques are employed to uncover latent student learning profiles from data traces. Comparison of the standard techniques (K-Means, K-Medoids, hierarchical clustering) informs the  modeling decision to partition the dataset into two or three groups of similar behavioral activity, via the cluster quality metrics computed. By applying binary clustering with K-Means, the two groups showcase distinct overall trends in platform engagement, although directly associating the behavioral profile to distinct exam outcomes is not clear-cut at the individual level. Indeed, both clusters are associated to similar aggregate statistics of outcome performance.
Nevertheless, the unsupervised analysis serves to complement the predictive models by unveiling intrinsic behavioral patterns existing in the dataset at large.

The rest of the paper is organized as follows. In Section \ref{sec:dataset_description} the preprocessing steps performed on the Moodle trace dataset are described, jointly with the grade records.
Descriptives are evaluated, documenting at length the characteristics of the cohort. These serve as further clarification of the scope of the analysis and of the limitations of the dataset and our approach. In Section \ref{sec:methodology}, the machine learning methodologies employed are described for both the predictive tasks and the clustering task, while in Section \ref{sec:results} results are reported and interpreted.
Section \ref{sec:conclusions} draws the conclusions
of the work.

\section{Dataset description}
\label{sec:dataset_description}
The focus is on the records of online activity, i.e.\ the logs - describing the time of access, the user, and the type of activity - and on relating them with the corresponding academic outcome on the exam attempt. These data were collected during a period of seven academic years spanning from 2017 to 2024 for a total of 1065 unique students. Moreover, many of these students have enrolled in more than one course, amounting to a total of 2097 unique student-course pairs. 
Our analysis is based on two complementary datasets:
\begin{enumerate}
  \item \textbf{\texttt{logs}}: A longitudinal  file in which each observation records one Moodle event. Relevant features recorded by the platform include the anonymised student identifier (\texttt{pid}), the specific course and module that the student is attending (\texttt{modul}), the semester and the year in which the course was attended, the event timestamp (\texttt{logdate}), and the event category (\texttt{eventname}).
  \item \textbf{\texttt{grades}}: A per-student grades file containing the module examination result (\texttt{result}) and date for each attempt, up to the three possible ones. Students are associated to the records in \texttt{logs} by having the same \texttt{pidModulSemester} (\pMS) identifier, obtained by aggregating the \texttt{pid}, \texttt{modul} and semester name
  .
\end{enumerate}
In the supervised learning pipeline, the two files are joined on \pMS, so that the activity relative to a specific module and semester is related to its corresponding grade.
The actions performed in the \texttt{logs} file are identified by a \texttt{time\_interval}, an ordinal variable with possible values $\{1,2,3 \}$, indicating when the event has happened in relation of the exam attempts\footnote{The value \texttt{time\_interval} = 1 is assigned for actions taken before the first attempt, 2 for actions between first and second, 3 for actions between the second and the third.}. 
This allows to remove from the feature matrix actions that are not relevant to a specific exam attempt, therefore excluding possible sources of look-ahead bias.
Finally, students who never sat the examination are excluded from the 
analysis, as no outcome label is available for them. 

On the other end, the unsupervised analysis requires only the \texttt{logs} file, since the interest lies in modeling the learning process, but the time intervals are kept in order to inspect the distributions pertaining different stages of the learning process.

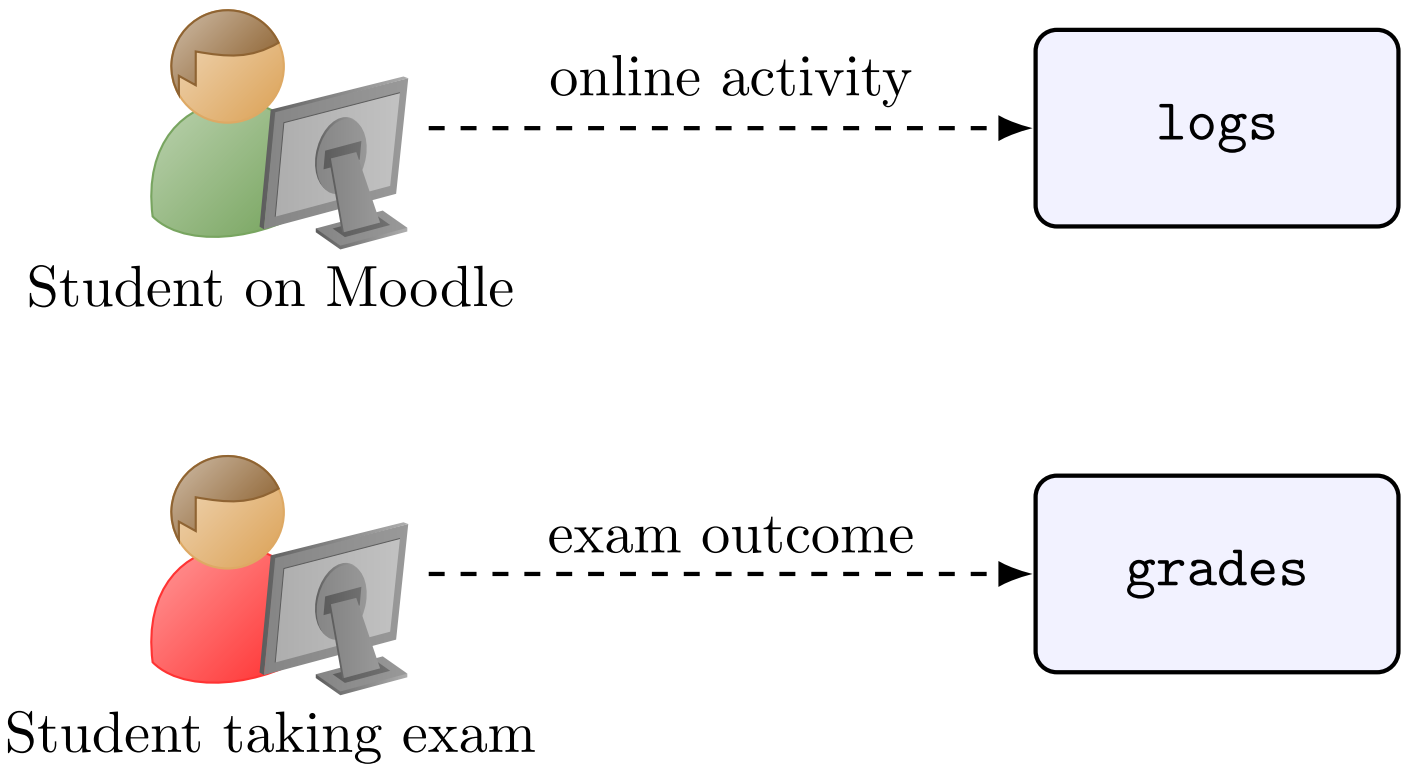
\begin{figure}[htbp]
\centering
\begin{tikzpicture}[>=Latex, node distance=3cm and 4cm, box/.style={draw, rounded corners, thick, fill=blue!5, minimum width=2.4cm, minimum height=1.3cm, align=center}]
\node (s1) {\tikz \node[scale=3][person,monitor] {};};
\node[below=-0.2cm of s1] {Student on Moodle};
\node[box, right=of s1] (logs) {\texttt{logs}}; 
\draw[->, thick,dashed] (s1) -- node[above] {online activity} (logs); 
\node[below=1cm of s1] (s2) {\tikz \node[scale=3][person,shirt=red,monitor] {};};
\node[below=-0.2cm of s2] {Student taking exam};
\node[box, right=of s2] (grades) {\texttt{grades}}; 
\draw[->, thick,dashed] (s2) -- node[above] {exam outcome} (grades); 
\end{tikzpicture}

\caption{Data collection process linking Moodle activity logs and examination outcomes.}
\label{fig:data_collection}

\end{figure}

\subsection{Event Categorization}

\subsubsection{Engagement type features}

In line with standard learning-analytics practice, fine-grained Moodle events are aggregated into interpretable activity classes and complemented with coarse-grained overall temporal descriptors, thereby preserving the main behavioral structure of the logs while keeping the representation readable and suitable for modeling. From a statistical standpoint, this coarsening of events serves to avoid overfitting and to ease interpretation.
The raw Moodle events were aggregated into six mutually exclusive macrocategories based on the type of action that the student is performing. Each student is represented by the count of events in each macrocategory during the module enrolment period, divided by \texttt{time\_interval}. Aggregation leads to the following macrocategories:
\begin{description}
    \item[] \texttt{Assignment/Submission Activities:} This category captures all student activities related to formal assignments and submissions. It represents the active engagement phase of completing and submitting work for grading, as well as accessing feedback related to those submissions. It includes file uploads, submission creation, and viewing instructor comments;
    \item[] \texttt{High-Stakes Assessments:} This category focuses on structured, formal evaluation activities, primarily quizzes and tests (often timed or credit-bearing). The events reflect the process of starting, working on, and finalizing official attempts, which are typically critical for course progression and final grades;
    \item[] \texttt{Low-Stakes/Formative Activities:} This category groups interactions with non-critical, practice-oriented, or self-assessment tools. These activities (like choices, simple feedback forms) are generally used for self-regulation, instant feedback, or light participation and do not carry the high weight of formal exams;
    \item[] \texttt{Content/Resource Viewing:} This is a fundamental category representing passive consumption of learning material. It tracks activities where the student is accessing or viewing core course content, such as e-books, resource files (PDFs, documents), static web pages, or external links (URLs) provided by the instructor;
    \item[] \texttt{Collaboration and Communication:} This category captures activities focused on social and interactive learning. It includes participating in forums (creating posts, viewing discussions), using chat tools, and collaborative content creation (e.g., wikis). It is an indicator of peer-to-peer and student-to-instructor communication;
    \item[] \texttt{General Course Interaction/Navigation:} This represents the general "overhead" and navigation within the LMS. It includes viewing the main course page, checking grade reports, navigating to user reports, and viewing general course information pages. It is a broad measure of presence and meta-cognitive monitoring of course status and grades.
\end{description}

\subsubsection{Temporal Engagement Features}
Beyond raw event counts, temporal features that characterize the rhythm of engagement are computed, namely the overall activity span and the regularity with which students access the LMS. This information is important because two students may generate a comparable number of events while following very different learning strategies: one may distribute activity consistently over the module, whereas another may concentrate activity shortly before the exam. Prior work in educational data mining has shown that such temporal patterns associated with procrastination behavior relate to student performance \cite{hooshyar2019mining}. Similarly, the use of summary engagement features about students' interaction with online learning environments over time have been shown to improve performance prediction, beyond simple aggregate activity measures \cite{brahim2022predicting}. Therefore temporal descriptors are included to make the representation of each student sensitive not only to how much they interact with Moodle, but also the span over which these interactions occur.
\begin{description}
  \item[] \texttt{days\_between:} Total duration between a student's first and last recorded log event in the module: $d_{\text{total}} = t_{\text{last}} - t_{\text{first}}$. This feature captures the temporal breadth of participation and helps distinguish sustained engagement from short, concentrated bursts of activity.
  \item[] \texttt{distinct\_days:} Number of distinct calendar dates on which at least one event was recorded. This metric captures the recurrence of study activity independently of session length, providing a proxy for regularity and continuity in the learning process.
\end{description}
These temporal measures are coarse, aggregate descriptors rather than fine-grained session-level metrics, chosen as such due to the sporadic and sparse nature of the activities recorded.
Nonetheless, taken together these features help distinguish different learner profiles which may not be separable using aggregate event counts alone, such as highly engaged students from sporadic users.

\subsection{Final Feature Matrix}
\label{sec:Final_Feature_Matrix}
After aggregating the raw Moodle events, each student-module-semester observation is represented by a compact feature vector that combines behavioral intensity and temporal engagement. The resulting feature matrix for the supervised pipeline is denoted by $\mathbf{X} \in \mathbb{R}^{n \times 10}$: $n$ is the number of \pMS observations, and the ten columns comprise the two identifiers \pMS and \texttt{time\_interval}, used to relate the feature matrix with the results, and the
eight columns corresponding to the six event macrocategories, \texttt{days\_between}, and \texttt{distinct\_days}. The event-count variables quantify how frequently students interact with different types of LMS resources and activities, while the temporal variables describe the span and volume of their participation. This representation therefore captures both the kind and the quantity of engagement, two complementary dimensions of online learning behavior. 

Table~\ref{tab:feature_matrix} reports the resulting feature matrix. Each row corresponds to one anonymized \pMS  and time interval identifier, and each column corresponds either to an aggregated Moodle activity macrocategory or to a temporal engagement descriptor.

\begin{table}[ht]
\centering
\resizebox{\textwidth}{!}{%
\begin{tabular}{cccccccccc}
\textbf{\pMS} &
\texttt{time\_interval} &
\textbf{Assignment} &
\textbf{Collaboration} &
\textbf{Content} &
\textbf{Navigation} &
\textbf{High-Stakes} &
\textbf{Low-Stakes} &
\textbf{distinct\_days} &
\textbf{days\_between} \\
\midrule
000a0fdb42\_M01\_A17 & 1 & 0  & 5   & 85  & 100 & 7 & 0 & 24  & 126 \\
000a0fdb42\_M02\_A17 & 1 & 0  & 3   & 87  & 34  & 0 & 0 & 25  & 121 \\
008e12295e\_M04\_A17 & 2 & 0  & 61  & 90  & 118 & 0 & 0 & 27  & 156 \\
008e12295e\_M07\_A17 & 1 & 15 & 55  & 186 & 193 & 0 & 0 & 49  & 163 \\
008e12295e\_M08\_A17 & 1 & 0  & 95  & 121 & 101 & 0 & 0 & 46  & 163 \\
013c210109\_M05\_A17 & 1 & 0  & 73  & 118 & 243 & 0 & 0 & 56  & 165 \\
013c210109\_M06\_A17 & 1 & 0  & 65  & 293 & 424 & 0 & 0 & 64  & 165 \\
01bd69f120\_M07\_A17 & 1 & 18 & 1   & 124 & 162 & 0 & 0 & 29  & 164 \\
\bottomrule
\end{tabular}%
}
\caption{Illustrative final feature matrix.}
\label{tab:feature_matrix}
\end{table}

The same feature matrix is used for both supervised learning tasks (classification/ regression) to ensure that differences in performance are attributable to the modeling objective and algorithm rather than to changes in the predictor set. For classification, the target variable is the binary outcome
\begin{equation}
    y_{\text{class}} = \mathbf{1}[\texttt{result} \geq 4],
    \label{eq:classification_target}
\end{equation}
where a value of 1 indicates that the student passed the module and a value of 0 indicates failure. This threshold follows the Swiss grading system, in which 4 is the minimum passing grade. For regression, the target is the continuous examination score,
\begin{equation}
    y_{\text{reg}} = \texttt{result} \in [0,6],
    \label{eq:regression_target}
\end{equation}
which preserves the full information contained in the numerical grade. The classification task is therefore oriented toward early identification of at-risk students, whereas the regression task evaluates whether LMS engagement patterns can explain finer-grained variation in academic achievement. The target matrix is identified by the same \pMS and \texttt{time\_interval} columns and reports both the continuous \texttt{result} value and the binary \texttt{outcome}. An explicative target matrix is reported in Table~\ref{tab:target}.
\begin{table}[ht]
\centering
\footnotesize
\begin{tabular}{cccc}
\textbf{\pMS} & \texttt{time\_interval} & \textbf{result} & \textbf{outcome} \\
\midrule
000a0fdb42\_M01\_A17 & 1 & 3.5 & 0 \\
000a0fdb42\_M02\_A17 & 1 & 4.0 & 1 \\
008e12295e\_M04\_A17 & 2 & 5.0 & 1 \\
008e12295e\_M07\_A17 & 1 & 5.5 & 1 \\
008e12295e\_M08\_A17 & 1 & 5.5 & 1 \\
013c210109\_M05\_A17 & 1 & 5.5 & 1 \\
013c210109\_M06\_A17 & 1 & 3.0 & 0 \\
01bd69f120\_M07\_A17 & 1 & 5.0 & 1 \\
\bottomrule
\end{tabular}
\caption{Illustrative target matrix. Both the regression and classification targets are showed. The \texttt{time\_interval} identifies the exam attempt.}
\label{tab:target}
\end{table}

\subsection{Overview of the dataset}
To provide an initial description of the dataset, descriptive figures on the student population's log records are reported, after preprocessing the engineered features.
The quantitative findings in these descriptive statistics lend themselves to qualitative interpretation, as well as providing a
justification for the design choices before performing modeling.

The first observation involves the distribution of frequencies of different courses undertaken by individual students, reported in Table \ref{tab:courses_per_pid}.
Seen as the majority of the students undertook multiple courses, the modeling decision was to consider as separate instances in the dataset different \pMS, corresponding to a student and a specific course. Therefore, the same student data but linked to a different course is treated separately.
This is also justified by the fact that different courses may come with different behavioral engagement patterns by the same individual, as well as different final results.

Another observation involves the distribution of engagement intervals (the time inbetween attempts) in the dataset, reported in Table \ref{tab:behavioral_categories_per_pMS}. In particular, this is indication of how individual \pMS are associated with behavioral activities in different stages. The vast majority of \pMS (96.2\%) are found to pertain to engagement unfolding in just one time interval, thus preventing a longitudinal description of the engagement evolution for different intervals. 

\begin{figure}
    \centering
    \begin{subfigure}[t]{0.48\linewidth}
        \centering
        \includegraphics[width=.9\linewidth]{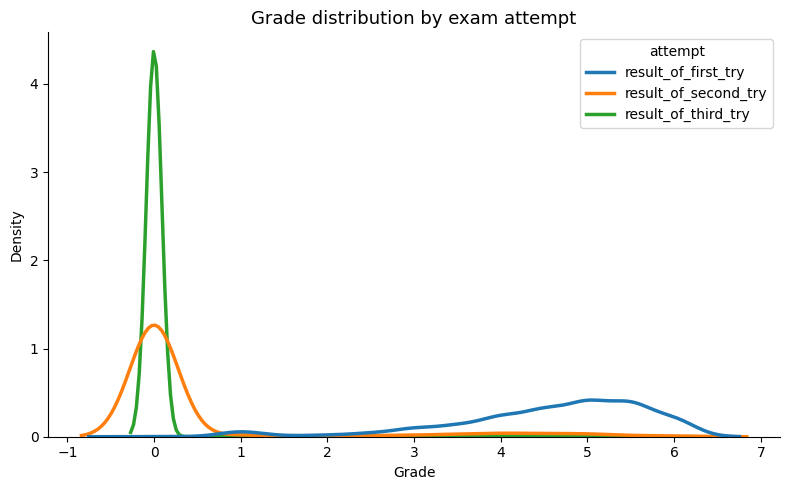}
        \caption{Distribution of results by attempt.}
        \label{fig:grade_by_attempt}
    \end{subfigure}
    \hfill
    \begin{subfigure}[t]{0.48\linewidth}
        \centering
        \includegraphics[width=.9\linewidth]{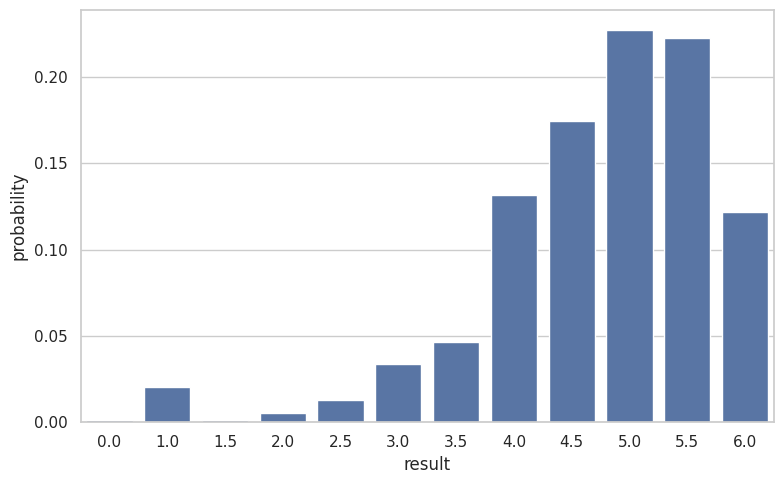}
        \caption{Histogram of results on the first attempt.}
        \label{fig:hist_first_attempt}
    \end{subfigure}
    \caption{Distribution of grades and results. The proportion of failed exams over the total is for the first attempt $234/1935$.}
    \label{fig:grade_result_distributions}
\end{figure}

Finally, the distribution of grades obtained at different attempts, plotted in Figure \ref{fig:grade_by_attempt}, highlights how grades in the first try are generally positive with a disperse distribution, while most of the mass is concentrated towards a 0 grade for subsequent attempts.
Taking these facts into consideration, particularly the imbalance between the numerosity of first attempt tries and subsequent ones, the decision was to consider henceforth only the analysis of data coming from the first attempt, namley with \texttt{time\_interval} = 1. This amounts to considering 1935 out of the total 2097 student-course pairs.

\begin{table}[ht]
    \centering
    \begin{tabular}{rccccc}
\makecell{Number of \\ courses per \texttt{pid}} & 1 & 2 & 3 & 4 & 5 \\ \hline
        \% & 18.7 & 62.4 & 15.5 & 2.8 & 0.6 \\
        \hline
        
    \end{tabular}
    \caption{Frequency of multiple courses per \texttt{pid}.}
    \label{tab:courses_per_pid}
\end{table}

\begin{table}[ht]
    \centering
    \begin{tabular}{rccccc}
        \texttt{time\_interval}  & 1 & 2 & 3 & 1 \& 2 & 2 \& 3 \\
        \hline 
         \% & 88.7 & 6.5 & 1.0 & 3.5 & 0.1 \\ \hline
    \end{tabular}
    \caption{Percentage of engagement types for \pMS instances.}
    \label{tab:behavioral_categories_per_pMS}
\end{table}

\begin{figure}[htbp]
    \centering
    \includegraphics[height=0.18\textheight]{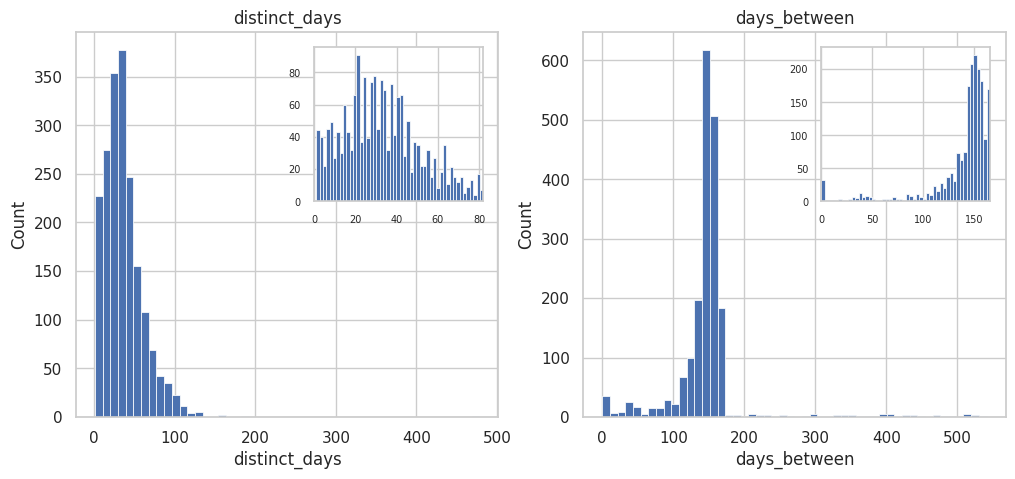}
    \caption{Distributions of distinct active days and activity span for student-module-semester observations in the first examination interval. Main panels show the complete observed ranges, while inset panels magnify the lower-count regions.}
    \label{fig:temporal_features_descriptives}
\end{figure}

\begin{figure}[htbp]
    \centering
    \includegraphics[width=.85\linewidth]{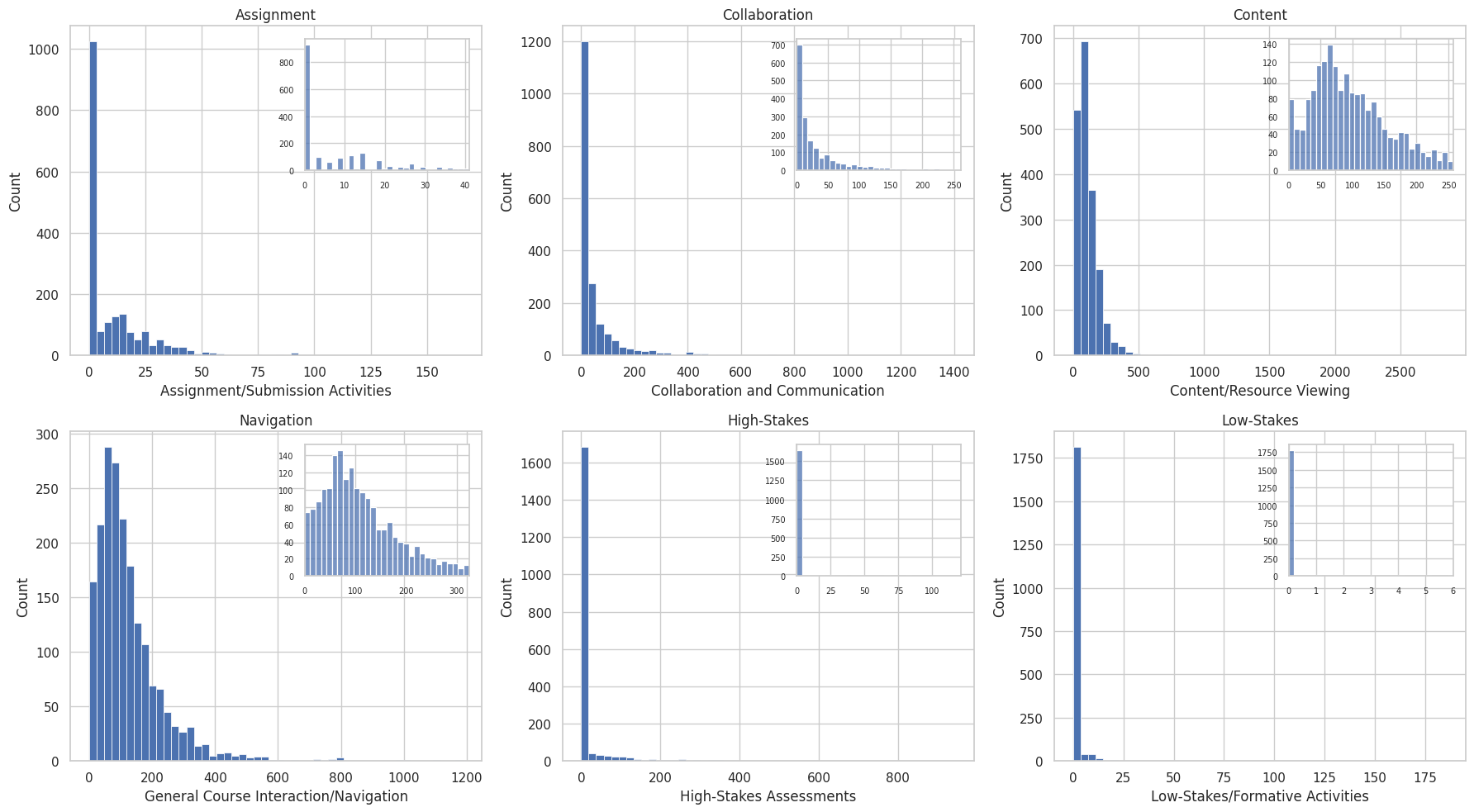}
    \caption{Empirical distributions of event counts across the six behavioral activity macrocategories for student-module-semester observations in the first examination interval. Main panels show the complete observed ranges, while inset panels magnify the lower-count regions to reveal the strongly right-skewed and zero-inflated distributions.}
    \label{fig:placeholder}
\end{figure}

The visual inspection of behavioral activity features (2 temporal features and 6 behavioral counts) for \pMS observations at time interval = 1 highlights the distributional trends for the dataset. In all the insets of the following figures, the distribution pertaining to the mass of each distribution capped at 95th percentile is shown, to discard outlier contributions. 
Figure \ref{fig:temporal_features_descriptives} reports the distributions of the temporal features. The volume of engagement (\texttt{distinct\_days}) is concentrated broadly in the 0-80 range, with few outliers, highlighting the heterogeneity of effort among students. The time span of using the platform (\texttt{days\_between}) is instead peaked at roughly 150 days, meaning that most students use the platform at the start and at the end of the semester.
Turning to the behavioral activity counts themselves, Table \ref{tab:statistics} and Figure \ref{fig:placeholder} characterize the six event macrocategories. All six variables display a strongly right-skewed, zero-inflated distribution, a pattern typical of LMS interaction logs: for every category the median sits well below the mean. This indicates that a small subset of highly active students generates a disproportionate share of events, while the bulk of the population interacts far more sparingly. The insets in Figure \ref{fig:placeholder}  show that once the outliers of large engagement are excluded, Content and Navigation approach a smoother, unimodal decay, whereas Assignment, High-Stakes, and Low-Stakes retain a more discrete, count-like profile consistent with their episodic nature, as submissions, quiz attempts, and formative exercises occur at fixed points in the course rather than continuously.

The prevalence of zero engagement, reported in Table \ref{tab:zero_activity}, further differentiates the six categories along a passive/active axis. Content-viewing and Navigation are almost universal, with only 1.034\% and 0.103\% of \pMS showing no recorded events respectively, meaning that essentially every student accesses course material and the course page at least once, which is close to a precondition for participating in the module at all. Assignment submission is comparatively less universal (47.865\% with zero events), plausibly reflecting that not every module requires graded submissions, or that some students do not complete them. High-Stakes and Low-Stakes activities are by far the sparsest (83.679\% and 91.731\% zero, respectively); since these categories aggregate quiz- and formative-tool usage, this high zero rate more likely reflects heterogeneous adoption of these Moodle features across courses and instructors than uniform disengagement by students, a point relevant to the correlation analysis below.

\begin{table}[ht]
\centering
\resizebox{\textwidth}{!}{
\begin{tabular}{lcccccccc}
 & \textbf{Assignment} &
\textbf{Collaboration} &
\textbf{Content} &
\textbf{Navigation} &
\textbf{High-Stakes} &
\textbf{Low-Stakes} &
\textbf{distinct\_days} &
\textbf{days\_between} \\
 \midrule
mean & 10.898 & 56.952 & 109.377 & 125.964 & 18.843 & 1.181 & 36.375 & 147.958 \\
std & 17.083 & 115.912 & 103.078 & 112.895 & 71.032 & 8.311 & 25.703 & 57.624 \\
min & 0.000 & 0.000 & 0.000 & 0.000 & 0.000 & 0.000 & 1.000 & 0.000 \\
Q1 & 0.000 & 4.000 & 53.000 & 57.000 & 0.000 & 0.000 & 20.000 & 138.000 \\
median & 3.000 & 16.000 & 90.000 & 98.000 & 0.000 & 0.000 & 32.000 & 149.000 \\
Q3 & 15.000 & 54.000 & 141.000 & 162.000 & 0.000 & 0.000 & 47.000 & 157.000 \\
max & 166.000 & 1404.000 & 2857.000 & 1188.000 & 944.000 & 186.000 & 478.000 & 541.000 \\
\bottomrule
\end{tabular}
}
\caption{Empirical statistics from the individual distributions of behavioral engagement patterns in the dataset
, pertaining to data of \pMS registered for \texttt{time\_interval} = 1.}
\label{tab:statistics}
\end{table}

\begin{table}[ht]
    \centering
    \resizebox{\textwidth}{!}{
\begin{tabular}{lcccccc}
& \textbf{Assignment} &
\textbf{Collaboration} &
\textbf{Content} &
\textbf{Navigation} &
\textbf{High-Stakes} &
\textbf{Low-Stakes} \\
\midrule 
$\%$ & 47.865 & 10.966 & 1.034 & 0.103 & 83.679 & 91.731 \\
\bottomrule 
\end{tabular}
}
\caption{Percentage of \pMS instances with no engagement activity.}

\label{tab:zero_activity}
\end{table}

\begin{figure}[H]
    \centering
    \begin{subfigure}[t]{0.54\linewidth}
        \centering
        \includegraphics[height=0.19\textheight]{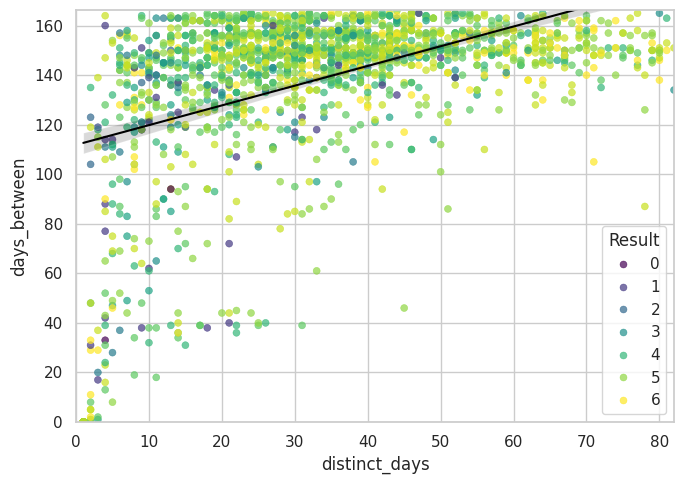}
        \caption{Scatterplot of the temporal features, with regression line highlighted. The Spearman correlation between variables is measured at $\rho = 0.389$. The color represents the final result attained at the first examination. The bulk of the distribution (first 95\% of each variable) is considered.}
        \label{fig:temporal_features_correlation}
    \end{subfigure}\hspace{0.04\linewidth}
    \begin{subfigure}[t]{0.4\linewidth}
        \centering
        \includegraphics[height=0.19\textheight]{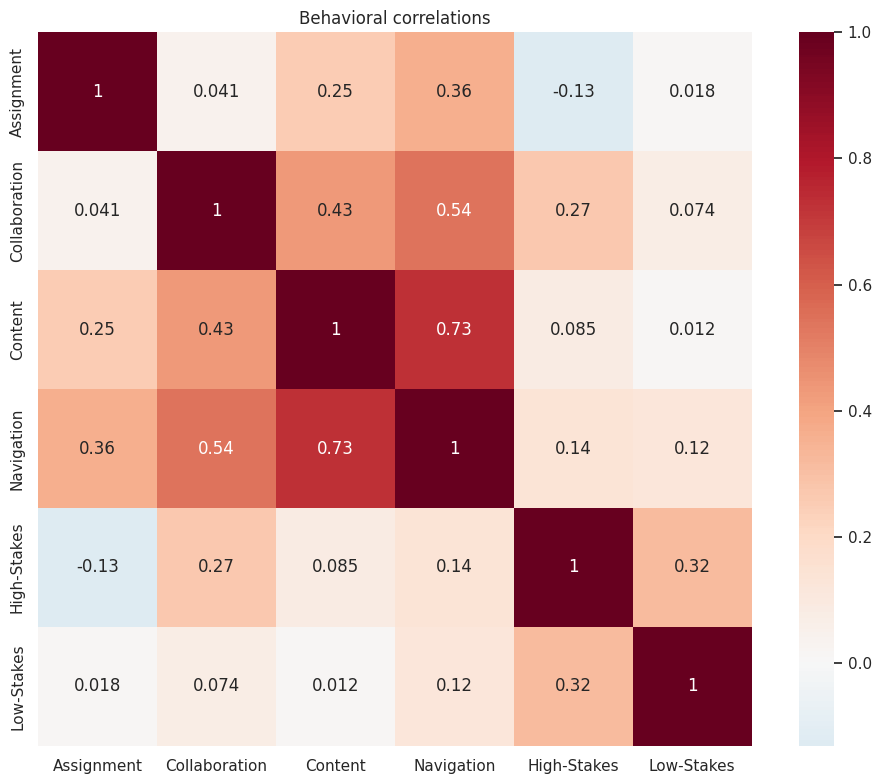}
        \caption{Spearman correlations between the six behavioral features. Low correlation is present between assignment completion variables, while high correlation exists between the two tied variables of site navigation and content viewing.}
        \label{fig:behavioral_correlations}
    \end{subfigure}
    \caption{Correlation structure of Moodle engagement in the first examination interval. Panel~(a) shows the scatterplot of the two temporal engagement features, highlighting moderate correlation. A trend on better result is difficult to isolate. Panel~(b) reports pairwise Spearman rank-correlation coefficients among the behavioral  macrocategories.}
    \label{fig:correlations}
\end{figure}

Figure \ref{fig:temporal_features_correlation} shows the scatterplot of the two temporal features for the bulk of the observations, with color indicating the result attained in each \pMS instance. The two variables are moderately correlated (Spearman $\rho = 0.389$), which is expected given their structural dependence: the number of distinct active days cannot exceed the activity span. However, no clear gradient towards higher grades emerges from these two features alone. This suggests that the behavioral event counts may carry complementary information, and could therefore add predictive value to the models.
Figure \ref{fig:behavioral_correlations} reports the pairwise Spearman rank-correlations \cite{spearman1904correlation} among the six macrocategories. The strongest association is between Content and Navigation ($r = 0.73$), consistent with both capturing general, low effort browsing behavior. Collaboration correlates moderately with Navigation ($r = 0.54$) and Content ($r = 0.43$), indicating that forum and discussion participation tends to occur jointly with, but is not fully explained by, general browsing. Assignment submission, by contrast, is only weakly related to the other categories ($|r| \leq 0.36$ throughout) and essentially uncorrelated with Collaboration ($r = 0.041$) and Low-Stakes activity ($r = 0.018$), suggesting it taps a largely distinct behavioral dimension. Notably, Assignment shows a small negative correlation with High-Stakes engagement ($r = -0.13$)  the only negative pair in the matrix; given the course-level heterogeneity in quiz usage noted above, this is more plausibly a compositional effect (modules emphasizing assignments over quizzes, or vice versa) than an individual-level trade-off. Overall, the correlation structure suggests the six macrocategories are not redundant proxies for a single "activity level" factor, but capture at least two to three partially distinct behavioral dimensions, i.e. general platform browsing, collaborative participation, and assessment-related activity, which supports retaining all six as separate predictors rather than collapsing them into a single engagement index.


\section{Methodology}
\label{sec:methodology}
In this work, both supervised as well as unsupervised learning schemes are adopted to analyze the behavioral data of students.
In the context of supervised learning, several techniques are employed to analyze the relationship between student's features and academic performance, and compared in terms of predictive power.
Two tasks are considered, as introduced in Section \ref{sec:Final_Feature_Matrix}: a binary classification task, in which the target is whether a student passes or fails the module (according to eq.~\eqref{eq:classification_target}), and a regression task, in which the target is the final numerical grade (as defined in eq.~\eqref{eq:regression_target}).
In parallel, unsupervised methods are used in order to surface latent groupings in the feature space, identifying engagement profiles in an agnostic manner.

\begin{figure}[htbp]
\centering
\scalebox{0.8}{\begin{tikzpicture}[
    columnlabel/.style={font=\bfseries, align=center},
    block/.style={rectangle, rounded corners, draw=black, thick, align=center,
        text width=3.2cm, minimum height=1cm, fill=blue!8},
    branch/.style={rectangle, rounded corners, draw=black, thick, align=center,
        text width=3.2cm, minimum height=1cm, fill=green!8},
    output/.style={rectangle, rounded corners, draw=black, thick, align=center,
        text width=3.2cm, minimum height=1cm, fill=orange!12},
    final/.style={rectangle, rounded corners, draw=black, thick, align=center,
        text width=3.2cm, minimum height=1cm, fill=red!12},
    arrow/.style={-{Latex[length=2.5mm]}, thick}
]
    \node[columnlabel] at (0,2.10) {Features and target};
    \node[columnlabel] at (4.7,2.10) {Learning models};
    \node[columnlabel] at (9.2,2.10) {Outputs and\\interpretation};

    \node[block] (logs) at (0,1.05) {\textbf{Moodle logs\\+ exam records}};
    \node[block] (features) at (0,-0.35) {\textbf{Feature\\engineering}};
    \node[block] (matrix) at (0,-2) {\textbf{Student-module-semester\\feature matrix}};

    \node[branch] (supervised) at (4.7,0.55) {\textbf{Supervised\\learning}};
    \node[branch] (unsupervised) at (4.7,-1.35) {\textbf{Unsupervised\\learning}};

    \node[output] (predictive) at (9.2,0.55) {\textbf{Prediction\\+ feature \\ relevance}};
    \node[output] (profiles) at (9.2,-1.35) {\textbf{Engagement\\clusters}};
    \node[final] (insights) at (14.0,-0.35) {\textbf{Support to \\ monitoring and \\ intervention}};

    \draw[arrow] (logs) -- (features);
    \draw[arrow] (features) -- (matrix);

    \draw[arrow] (matrix.east) -- ++(0.65,0) |- (supervised.west);
    \draw[arrow] (matrix.east) -- ++(0.65,0) |- (unsupervised.west);

    \draw[arrow] (supervised.east) -- ++(0.65,0) |- (predictive.west);
    \draw[arrow] (unsupervised.east) -- ++(0.65,0) |- (profiles.west);
    
    \draw[arrow] (predictive.east) -- ++(0.65,0) |- (insights.west);
    \draw[arrow] (profiles.east) -- ++(0.65,0) |- (insights.west);
\end{tikzpicture}}
\caption{Overview of the analytical pipeline: data and feature construction, learning objectives, and final outputs for interpretation.}
\label{fig:pipeline}
\end{figure}
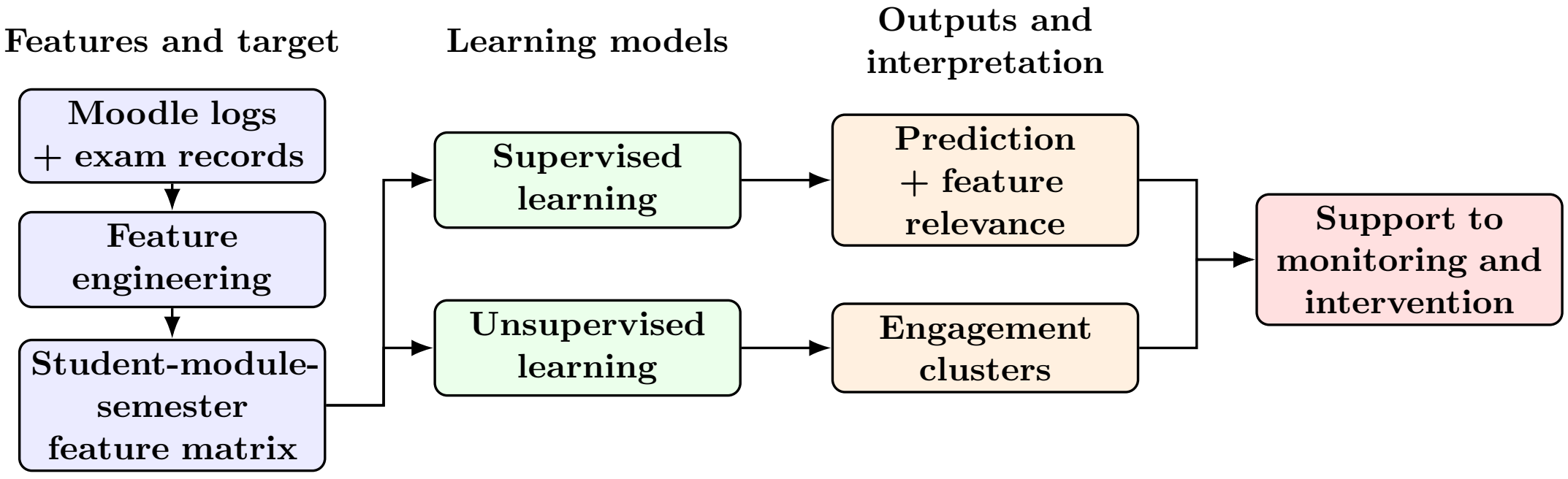

\subsection{Supervised Analysis}
For supervised ML methods a common protocol is designed to ensure comparability across models.
\begin{enumerate}
  \item \textbf{Train-test split.} The dataset is partitioned into 80\% training and 20\% test subsets. For classification, stratified sampling is used to preserve the empirical pass-fail distribution in both subsets.
  \item \textbf{Class imbalance treatment.}
  Two directions are followed:
  \begin{itemize}
      \item Keeping the same training set, in order to maximize overall performance. This choice is adopted for the regression task.
      \item Balancing the classes of the training set. This choice is adopted for the classification task. Since the fail class is substantially smaller than the pass class, models are trained after applying minority oversampling on the training set\footnote{Applying oversampling after the train-test split prevents synthetic information from leaking into the held-out test set and provides a more realistic estimate of generalization performance. Synthetic observations enter, however, the CV step both in training and test, meaning that tuning is calibrated on resampled variables too.} \cite{chawla2002smote}. Synthetic observations are generated by interpolation between minority-class instances and their $k$-nearest minority neighbours (default $k=5$). 
  \end{itemize}

\item \textbf{Hyperparameter selection.} Whenever the model is defined and trained on hyperparameters, their selection is performed through a stratified 5-fold cross-validation on the training set. Test-set metrics are not used during model selection. For classifiers, the optimization criterion is recall for the fail class (class 0), reflecting the practical objective of minimizing missed at-risk students. For regressors, the optimization criterion is the coefficient of determination, $R^2$.

\item \textbf{Final evaluation.} The selected model (with best hyperparameter) is re-fit on the full training set and evaluated on the held-out test set. 

\end{enumerate}
The quality of each task is evaluated with appropriate evaluation metrics:
\begin{enumerate}[i.]
    \item Classification performance is assessed with complementary metrics. Accuracy summarizes the overall proportion of correct predictions, while ROC-AUC measures ranking quality across decision thresholds. Because the fail class is the minority class and is the main target for early-warning intervention, class-specific precision, recall, and F1-score are reported, with particular emphasis on recall for class 0 (fail). As a more informative, additional metric due to class imbalance, Precision-Recall AUC (PR-AUC) is computed as average precision and reported.
    \item For regression, performance is evaluated using $R^2$, RMSE, and MAE:
    \begin{itemize}
      \item $R^2 = 1 - \frac{\text{SS}_{\text{res}}}{\text{SS}_{\text{tot}}}$ measures the reduction in squared prediction error relative to predicting the mean observed grade. A value of 1 indicates perfect predictions, 0 indicates no increase in explained variance, and a negative value indicates worse performance;
      \item $\text{RMSE} = \sqrt{\frac{1}{n}\sum_i(y_i - \hat{y}_i)^2}$ summarizes prediction errors in grade points, giving greater weight to large errors through squaring;
      \item $\text{MAE} = \frac{1}{n}\sum_i |y_i - \hat{y}_i|$ reports the average absolute difference between predicted and observed grades, also in grade points.
    \end{itemize}
    Here, $n$ is the number of evaluated observations and $y_i$, $\hat{y}_i$ are the observed and predicted grades, respectively. Lower RMSE and MAE values indicate smaller prediction errors, whereas higher $R^2$ values indicate better performance.
\end{enumerate}
Together, these metrics provide both threshold-dependent and threshold-independent evidence for classification, and both explanatory and error-based evidence for regression.

\subsubsection{Classification: Pass-Fail Prediction}
\label{sec:classification}
The classification task is performed by training models on the feature space of behavioral and temporal variables, with the aim of predicting the pass or fail class. Three classification algorithms that represent different modeling assumptions are compared: Logistic Regression as a paradigm of generalized linear models \cite{nelder1972generalized},  Random Forest \cite{breiman2001random} as an ensemble model based on bootstrap aggregation of trees, XGBoost \cite{chen2016xgboost} as an ensemble model based on boosting weak tree learners.
\begin{itemize}
    \item \textbf{Logistic Regression.} Logistic Regression (LR) models the conditional probability of passing as:
    \begin{equation}
        P(y=1 \mid \mathbf{x}) = \sigma\!\left(\beta_0 + \boldsymbol{\beta}^\top \mathbf{x}\right),
        \quad \sigma(z) = \frac{1}{1+e^{-z}},
        \label{eq:lr}
    \end{equation}
    where $\mathbf{x} \in \mathbb{R}^8$ is the feature vector, $\boldsymbol{\beta}$ is the coefficient vector, and $\sigma$ is the logistic sigmoid function. LR is included as an interpretable baseline because the estimated coefficients directly indicate the direction and relative strength of association between each feature and the log-odds of passing. The model assumes
    \begin{equation}
        \log\!\left(\frac{P(y=1 \mid \mathbf{x})}{1-P(y=1 \mid \mathbf{x})}\right)
        = \beta_0 + \boldsymbol{\beta}^\top \mathbf{x},
        \label{eq:log_odds}
    \end{equation}
    where the odds are the ratio between the probability of passing and the probability of failing. A positive coefficient therefore increases the log-odds, and consequently the probability of passing, whereas a negative coefficient decreases it. 

    \item \textbf{Random Forest Classifier.} Random Forests construct an ensemble of decision trees, each trained on a bootstrap sample of the data (random resample with replacement) and a random subset of candidate features at each split \cite{breiman2001random}. The final class prediction is obtained by majority vote,
    \begin{equation}
        \hat{y} = \operatorname{mode}\!\left\{T_b(\mathbf{x})\right\}_{b=1}^{B},
        \label{eq:rf}
    \end{equation}
    where $T_b$ denotes the prediction of tree $b$ and $B$ is the number of trees. This approach is well suited to LMS activity data because it can model nonlinear effects and interactions among engagement features while reducing variance through aggregation. A minimal grid search is performed over the hyperparameters $B \in \{100, 300, 500\}$ and $m_{\text{try}} \in \{2, 5, 8\}$, optimizing recall for the fail class. 
    Feature importances are computed using the mean decrease in impurity (MDI) criterion. For classification, node impurity is evaluated with the Gini index; for regression, the analogous splitting criterion is the reduction in squared error or variance. The impurity reductions associated with each feature are averaged over all trees and normalized to sum to one, so that larger values indicate features that contribute more strongly to the model's decisions.

    \item \textbf{XGBoost Classifier.} XGBoost is an ensemble method based on  boosting that builds an additive ensemble of weak learners, typically shallow decision trees \cite{chen2016xgboost}. At iteration $t$, the model minimizes a second-order approximation of the loss,
    \begin{equation}
          \mathcal{L}^{(t)} = \sum_{i=1}^{n}\left[g_i f_t(\mathbf{x}_i) +
          \tfrac{1}{2} h_i f_t(\mathbf{x}_i)^2\right] + \Omega(f_t),
          \label{eq:xgb}
    \end{equation}
    where $g_i$ and $h_i$ are the first- and second-order derivatives of the loss with respect to the current prediction, $f_t$ is the tree added at iteration $t$, and $\Omega(f_t) = \gamma T + \tfrac{1}{2}\lambda \|\mathbf{w}\|^2$ penalizes model complexity. The \texttt{binary:logistic} objective is used for search over $B \in \{100, 300\}$, $\text{max\_depth} \in \{3, 6, 9\}$, and learning rate $\eta \in \{0.01, 0.1, 0.3\}$, with \texttt{subsample} and \texttt{colsample\_bytree} fixed at 0.8.
\end{itemize}

\subsubsection{Regression: Examination Grade Prediction}
\label{sec:regression}
The regression task is performed by training models on the feature space, with the aim of predicting the continuous final grade. Three regression algorithms that represent different modeling assumptions are compared: LASSO regression as a  penalized linear model inducing feature sparsity \cite{tibshirani1996regression}, Random Forest and XGBoost models similarly to the classification task.
\begin{itemize}
    \item \textbf{LASSO Regression.} LASSO estimates a linear regression model with an $\ell_1$ penalty on the coefficients:
    \begin{equation}
        \hat{\boldsymbol{\beta}}_{\text{LASSO}} =
        \underset{\boldsymbol{\beta}}{\arg\min}\;
        \left\|\mathbf{y} - \mathbf{X}\boldsymbol{\beta}\right\|_2^2
        + \lambda \|\boldsymbol{\beta}\|_1.
        \label{eq:lasso}
    \end{equation}
    The $\ell_1$ penalty encourages sparse solutions and therefore supports variable selection. Features are standardized before fitting so that the penalty is applied on a comparable scale across predictors. The regularization strength $\lambda$ is selected with 5-fold cross-validation on $R^2$
    .

    \item \textbf{Random Forest Regressor.} The Random Forest framework is adapted to regression by averaging the predictions of individual trees rather than using majority voting \cite{breiman2001random}. Splits are selected to reduce mean squared error. Hyperparameters $m_{\text{try}} \in \{2, 5, 8\}$, $B \in \{100, 300, 500\}$, and $\text{max\_depth} \in \{10, 20, \text{None}\}$ are tuned by 5-fold cross-validation, maximizing $R^2$.

    \item \textbf{XGBoost Regressor.} XGBoost is also evaluated for grade prediction by replacing the classification objective with \texttt{reg:squarederror} \cite{chen2016xgboost}. The hyperparameter grid follows the classifier specification, and model selection is based on cross-validated $R^2$. Feature importances are extracted from the fitted model to support interpretation of the behavioral predictors.
\end{itemize}

\subsection{Unsupervised Analysis}
\label{sec:unsupervised}

The unsupervised analysis is formulated as a clustering problem, evaluating emergent Moodle activity patterns as groups of \pMS instances. The analysis is restricted to the first examination interval and uses the same eight behavioral features considered in the supervised tasks: the six activity macrocategories, activity span (\texttt{days\_between}), and number of distinct active days (\texttt{distinct\_days}). 
Because these features have markedly different scales and dispersions, and for comparison between methods, each variable is standardized.
Different clustering families are employed to assess different outcomes in terms of inferred profiles. K-Means \cite{jmac1967kmeans} partitions observations by optimizing a loss, typically the within-cluster sum of squared Euclidean distances
\begin{equation}
    \underset{C_1,\ldots,C_K}{\operatorname{argmin}}
    \sum_{k=1}^{K}\sum_{\mathbf{z}_i\in C_k}
    \left\|\mathbf{z}_i-\boldsymbol{\mu}_k\right\|_2^2,
    \label{eq:kmeans}
\end{equation}
where $C_k$ denotes cluster $k$ and $\boldsymbol{\mu}_k$ its centroid \cite{lloyd1982least}. K-Medoids is a variant that represents each cluster with an observed data point rather than a cluster mean. Hierarchical clustering \cite{ward1963hierarchical} (agglomerative/divisive) instead operates through a different paradigm that constructs deterministically a dendrogram, linking close observations through successive cluster mergers or subdivisions. 

The candidate number of clusters $K$ has a crucial role as an hyperparameter of optimization-based algorithms, and more generally in the interpretation of results. Its value was assessed in the range from $K=2$ to $K=7$. For K-Means and K-Medoids, the choice of 
$K$ is usually performed through the elbow method, whenever a clear-cut solution is found in terms of within sum-of-squares. As an additional measure, for all methods the silhouette coefficient is evaluated to assess
cluster compactness and separation. 
Since these criteria might not agree, especially by using different algorithms, the final selection of $K$ and corresponding partition is based on their joint interpretation and on the subsequent interpretability of the resulting engagement profiles, rather than on a single index.

After cluster estimation, profiles are characterized by their cluster sizes and feature-wise means and medians. 
Examination grades, which are not used to construct the clusters, are then introduced for external interpretation. Comparison is carried out over grade distributions, mean grades, and pass rates across the selected clusters. Distributional differences are evaluated with the two-sample Kolmogorov-Smirnov test, while the Mann-Whitney $U$ test provides a complementary rank-based comparison. This post-hoc analysis assesses whether independently derived engagement profiles are associated with academic outcomes without treating cluster membership as a supervised prediction of pass or fail status.

\section{Results}
\label{sec:results}

The analysis addresses two complementary aspects of the relationship between Moodle engagement and academic performance: the 
prediction 
of examination outcomes and the identification of engagement profiles associated with different outcomes, in the first attempt. The results are presented separately for pass-fail classification, grade prediction, and unsupervised clustering.

\subsection{Classification Results}
\label{sec:classification_results} 

Table~\ref{tab:classification_results} summarizes the predictive performance of the five classifier configurations on the held-out test set, which presents the same outcome proportions as the full dataset, and comprises of 47 failing and 340 passing observations. This imbalance makes the identification of failures, rather than overall accuracy alone, central to assessing the models' relevance for early-warning interventions. Results are reported at each model's default decision threshold.

\begin{table}[H]
\centering
\small
\begin{tabular}{lcccccc}
Model & Accuracy & ROC-AUC & Precision$_0$ & Recall$_0$ & Recall$_1$ & F1$_0$ \\
\midrule
Logistic Regression & 0.620 & 0.687 & 0.20 & 0.70 & 0.61 & 0.31 \\
Random Forest & 0.801 & 0.629 & 0.24 & 0.30 & 0.87 & 0.27 \\
Random Forest (CV) & 0.809 & 0.636 & 0.25 & 0.28 & 0.88 & 0.26 \\
XGBoost & 0.814 & 0.659 & 0.28 & 0.34 & 0.88 & 0.31 \\
XGBoost (CV) & 0.824 & 0.638 & 0.29 & 0.30 & 0.90 & 0.29 \\
\bottomrule
\end{tabular}
\caption{Classification performance on the held-out test set. All models were trained with SMOTE. Class 0 denotes fail and class 1 denotes pass; CV denotes five-fold hyperparameter selection targeting class-0 recall.}
\label{tab:classification_results}
\end{table}

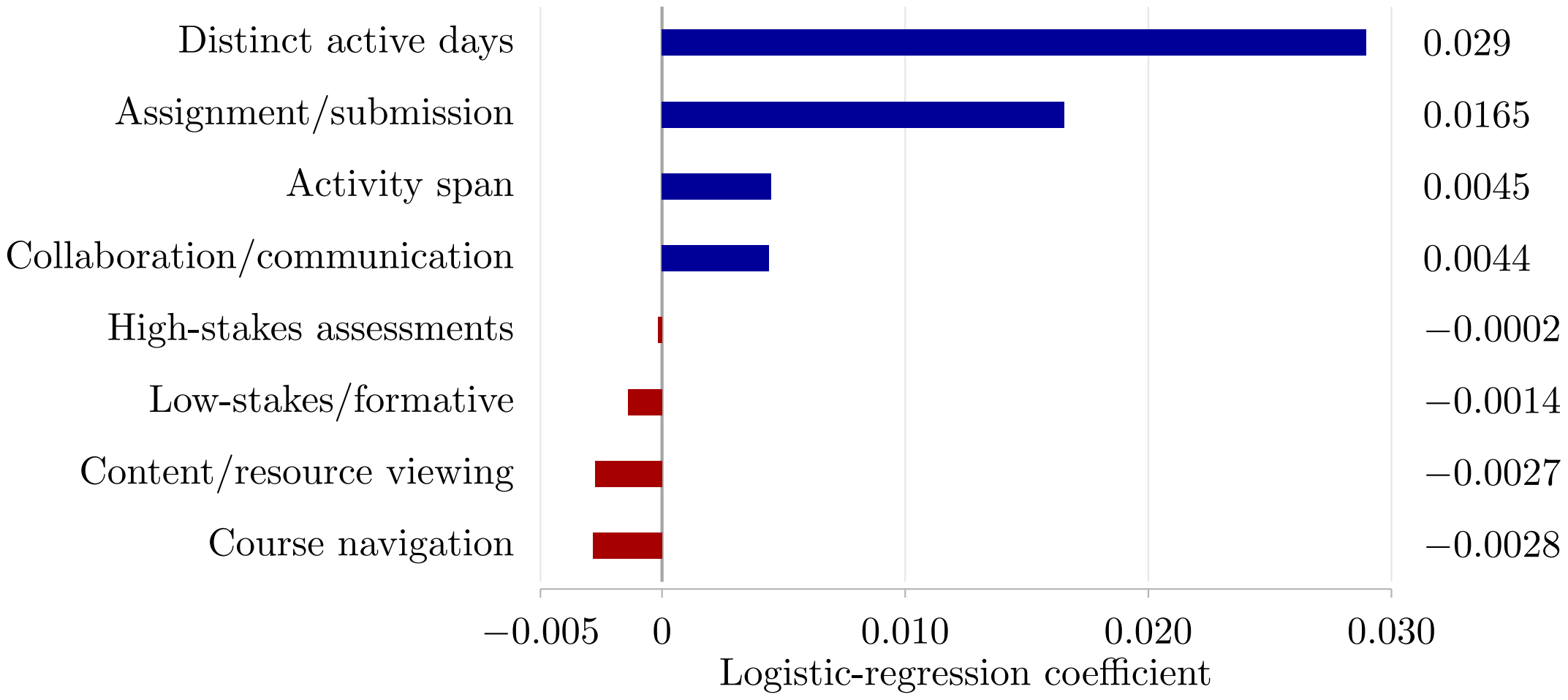
\begin{figure}[htbp]
\centering
\begin{tikzpicture}[x=1cm,y=0.65cm,font=\small]
  \foreach \position in {-1.1,0,2.2,4.4,6.6} {
    \draw[gray!20] (\position,-0.5) -- (\position,7.5);
  }
  \draw[gray!70,thick] (0,-0.5) -- (0,7.5);
  \foreach \feature/\coefficient/\row/\barcolor in {
    {Distinct active days}/0.028959/7/blue!60!black,
    {Assignment/submission}/0.016534/6/blue!60!black,
    {Activity span}/0.004479/5/blue!60!black,
    {Collaboration/communication}/0.004403/4/blue!60!black,
    {High-stakes assessments}/-0.000155/3/red!65!black,
    {Low-stakes/formative}/-0.001409/2/red!65!black,
    {Content/resource viewing}/-0.002748/1/red!65!black,
    {Course navigation}/-0.002845/0/red!65!black} {
    \pgfmathsetmacro{\barend}{220*\coefficient}
    \fill[\barcolor] (0,{\row-0.18}) rectangle (\barend,{\row+0.18});
    \node[anchor=east] at (-1.2,\row) {\feature};
    \node[anchor=west] at (6.75,\row)
      {\pgfmathprintnumber[fixed,precision=4]{\coefficient}};
  }
  \draw[gray!60] (-1.1,-0.6) -- (6.6,-0.6);
  \foreach \position/\ticklabel in {-1.1/$-0.005$,0/$0$,2.2/$0.010$,4.4/$0.020$,6.6/$0.030$} {
    \draw[gray!60] (\position,-0.6) -- (\position,-0.72);
    \node[anchor=north] at (\position,-0.8) {\ticklabel};
  }
  \node[anchor=north] at (2.75,-1.35) {Logistic-regression coefficient};
\end{tikzpicture}
\caption{Coefficients of the fitted logistic classifier.}
\label{fig:logistic_coefficients}
\end{figure}

Classification performance reveals a trade-off between identifying failures and limiting false alarms. Logistic regression achieves the highest fail-class recall (0.70) and ROC-AUC (0.687), but the lowest overall accuracy (0.620). It correctly identifies 33 of the 47 failing observations, while classifying 133 passing observations as failures. Its sensitivity to the minority class is therefore accompanied by low precision (0.20), indicating that most alerts would concern students who subsequently pass. Among the methodologies evaluated, logistic regression is consequently the most sensitive to failure at the default threshold, but also places the greatest burden on follow-up interventions. The coefficients fitted in the model, summarized in Figure \ref{fig:logistic_coefficients}, reveal that the most associated feature on exam passing probability is the amount of days spent on the platform, with the clear interpretation being that raw volume of learning is positively associated the outcome. Other features that are positively related with the result are volume of assignments performed, followed by the activity span and volume of collaborations.
On the other hand, the activities related to learning by course navigation, content viewing and formative activities provide a negative association on the result for our model. The coefficients suggest as an interpretation that volume and persistence on the platform, jointly with active engagement through assignments and collaborations are the hallmark of better performance, while more passive activities tend to be associated to worse outcomes. 

\begin{figure}[htbp]
\centering
  \includegraphics[width=0.45\linewidth,height=0.35\textheight,keepaspectratio]{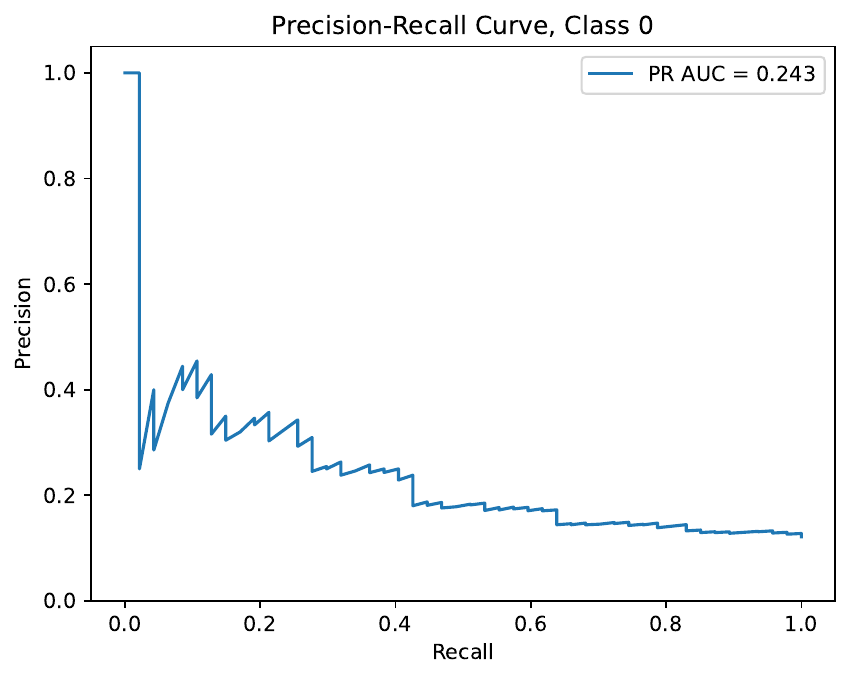}\hfill%
  \includegraphics[width=0.45\linewidth,height=0.35\textheight,keepaspectratio]{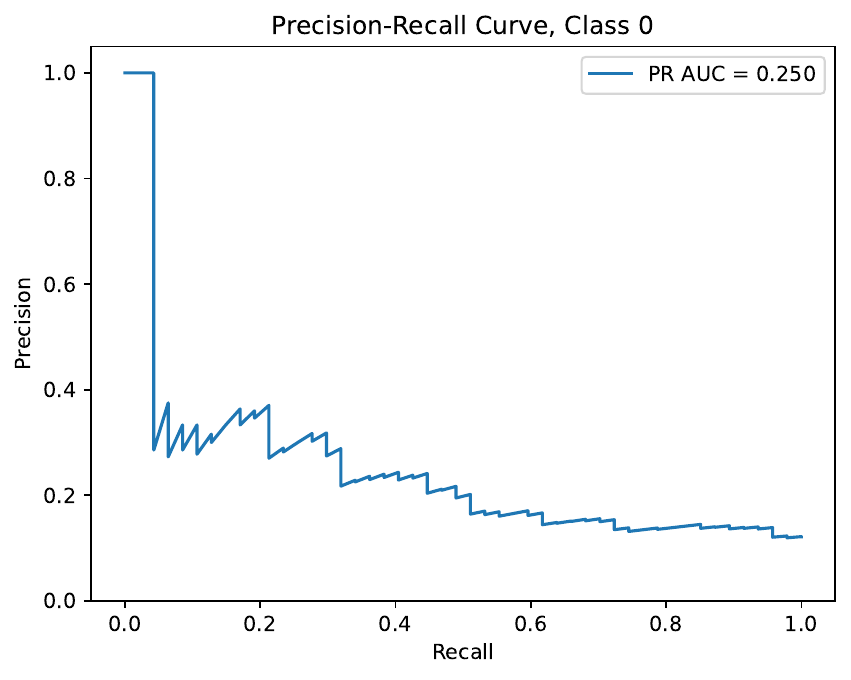}
\caption{Class-0 precision-recall curves on the held-out classification set for tuned Random Forest (left) and XGBoost (right). Average precision is 0.243 and 0.250, respectively.}
\label{fig:classification_pr_curves}
\end{figure}

In terms of model performance, the tree ensembles exhibit the opposite balance with respect to the logistic classifier, achieving higher accuracy but lower sensitivity to failure. Baseline Random Forest and XGBoost identify 14 and 16 of the 47 failing observations, respectively, with overall accuracies of 0.801 and 0.814. 
Hyperparameter tuning produces small increases in accuracy, to 0.809 for Random Forest and 0.824 for XGBoost, but reduces fail-class recall from 0.30 to 0.28 and from 0.34 to 0.30, respectively.
Cross-validation based on minority-class recall selects 300 trees and \texttt{max\_features}=5 for Random Forest. For XGBoost, the selected configuration uses 300 trees, \texttt{max\_depth}=9, \texttt{learning\_rate}=0.1, \texttt{subsample}=0.8, \texttt{colsample\_bytree}=0.8, \texttt{min\_child\_weight}=1, and \texttt{gamma}=0.
In spite of the hyperparameter selection step, failure detection on the held-out test set does not improved substantially. The higher accuracy of the ensembles primarily reflects their stronger performance on the majority pass class rather than a greater capacity to identify at-risk observations. A majority-class rule that predicts a pass for every observation would achieve an accuracy of 0.879, while identifying no failures. This comparison illustrates why overall accuracy alone does not capture performance on the early-warning task. The precision-recall curves in Figure~\ref{fig:classification_pr_curves} further characterize the trade-off between minority-class sensitivity and precision. Tuned Random Forest and XGBoost attain average precision of 0.243 and 0.250, respectively, compared with a fail-class prevalence of 0.121. These results indicate little capacity to prioritize failing observations, as reliable identification remains challenging. As further downside of ensemble models, the contrast between training and test performance indicates substantial overfitting in the tuned ensembles. Random Forest achieves training accuracy and ROC-AUC of 1.000, while XGBoost achieves training accuracy of 0.9996 and ROC-AUC of approximately 1.000. Their test ROC-AUCs, however, are only 0.636 and 0.638. 

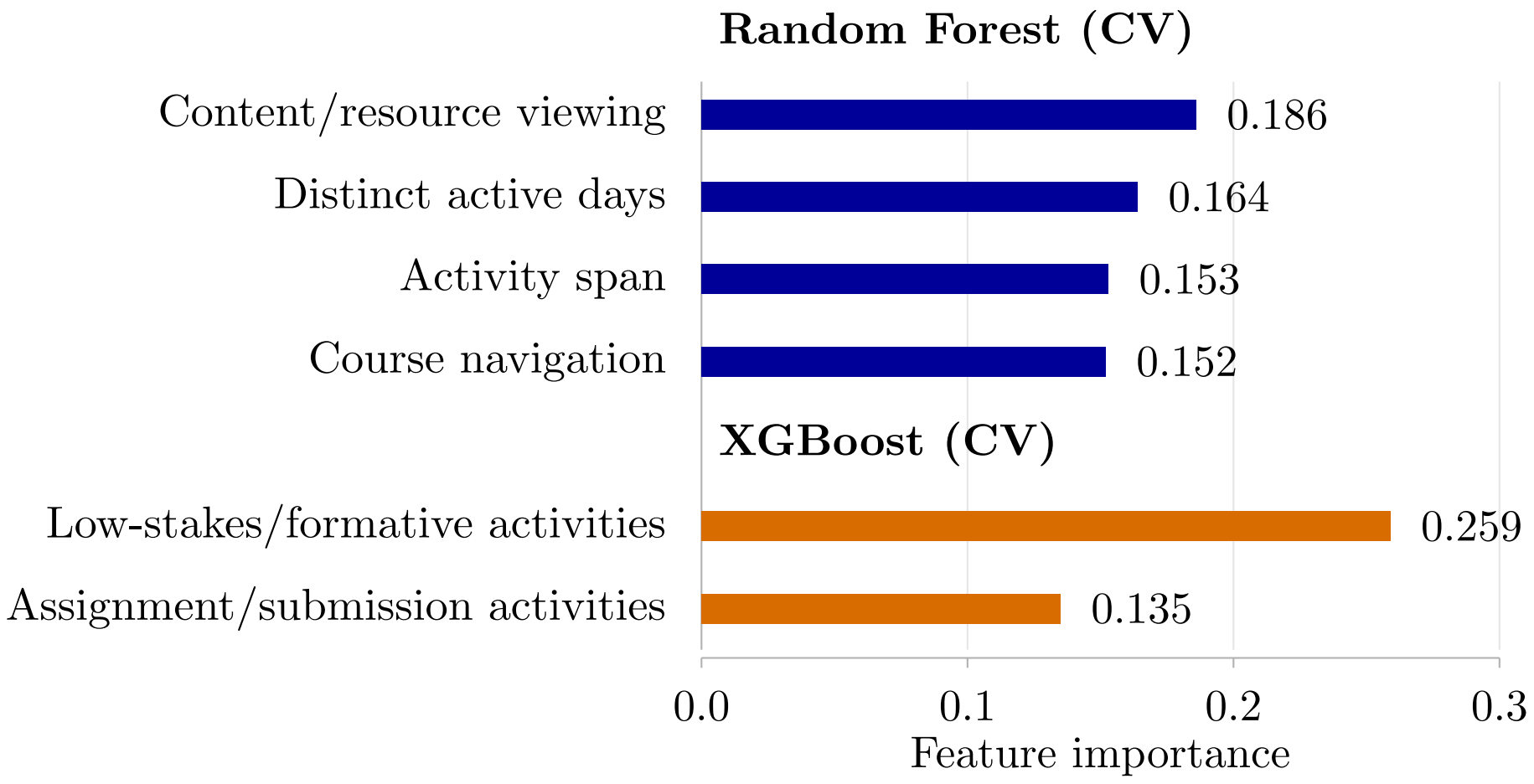
\begin{figure}[htbp]
\centering
\begin{tikzpicture}[x=21cm,y=0.65cm,font=\small]
  \foreach \tick in {0.1,0.2,0.3} {
    \draw[gray!20] (\tick,-0.5) -- (\tick,6.4);
  }
  \draw[gray!60] (0,-0.5) -- (0,6.4);
  \node[anchor=west,font=\small\bfseries] at (0,7) {Random Forest (CV)};
  \foreach \feature/\score/\row in {
    {Content/resource viewing}/0.186/6,
    {Distinct active days}/0.164/5,
    {Activity span}/0.153/4,
    {Course navigation}/0.152/3} {
    \fill[blue!60!black] (0,{\row-0.18}) rectangle (\score,{\row+0.18});
    \node[anchor=east,align=right,text width=5.8cm,xshift=-4pt] at (0,\row) {\feature};
    \node[anchor=west,xshift=3pt] at (\score,\row) {\score};
  }
  \node[anchor=west,font=\small\bfseries] at (0,2) {XGBoost (CV)};
  \foreach \feature/\score/\row in {
    {Low-stakes/formative activities}/0.259/1,
    {Assignment/submission activities}/0.135/0} {
    \fill[orange!85!black] (0,{\row-0.18}) rectangle (\score,{\row+0.18});
    \node[anchor=east,align=right,text width=5.8cm,xshift=-4pt] at (0,\row) {\feature};
    \node[anchor=west,xshift=3pt] at (\score,\row) {\score};
  }
  \draw[gray!60] (0,-0.6) -- (0.3,-0.6);
  \foreach \tick/\ticklabel in {0/0.0,0.1/0.1,0.2/0.2,0.3/0.3} {
    \draw[gray!60] (\tick,-0.6) -- (\tick,-0.72);
    \node[anchor=north] at (\tick,-0.8) {\ticklabel};
  }
  \node[anchor=north] at (0.15,-1.35) {Feature importance};
\end{tikzpicture}
\caption{Leading predictors in the tuned classification models: the four highest-ranked features for Random Forest and the two highest-ranked features for XGBoost. Values are model-specific importance scores and should be interpreted within each model rather than as directly comparable effect sizes.}
\label{fig:classification_feature_importance}
\end{figure}

Finally, Figure~\ref{fig:classification_feature_importance} highlights the contrasting engagement dimensions associated with examinations outcomes, as emphasized by the two ensembles. Resource use and temporal engagement dominate the leading Random Forest predictors, whereas assessment-related activities rank highest in XGBoost. Compared to the logistic model, the models lead to slightly different feature importances on the outcome. 

\subsection{Regression Results}
\label{sec:regression_results}
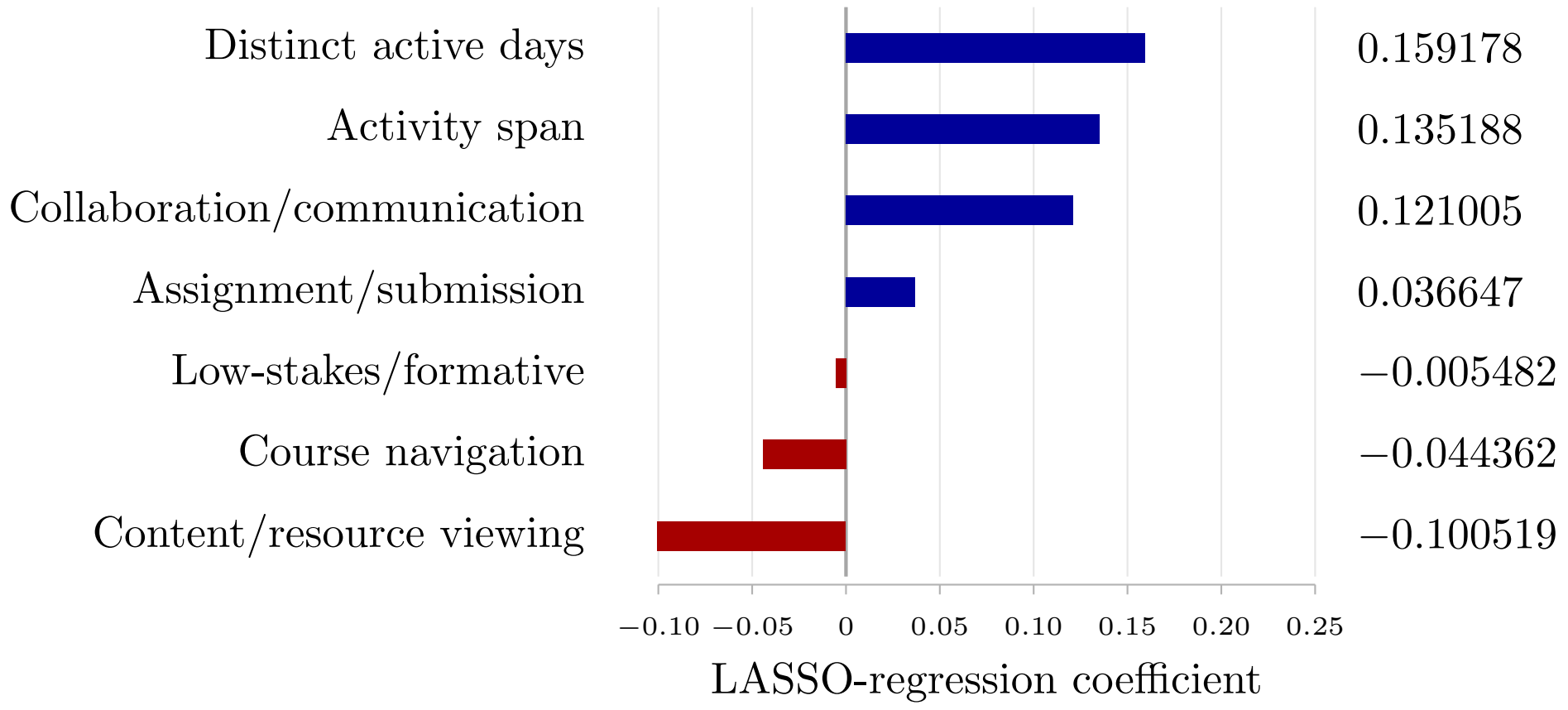
\begin{figure}[htbp]
\centering
\begin{tikzpicture}[x=1cm,y=0.65cm,font=\small]
  \foreach \position in {3.30,4.05,4.80,5.55,6.30,7.05,7.80,8.55} {
    \draw[gray!20] (\position,-0.5) -- (\position,6.5);
  }

  \draw[gray!70,thick] (4.80,-0.5) -- (4.80,6.5);

  \foreach \feature/\coefficient/\row/\barcolor in {
    {Distinct active days}/0.159178/6/blue!60!black,
    {Activity span}/0.135188/5/blue!60!black,
    {Collaboration/communication}/0.121005/4/blue!60!black,
    {Assignment/submission}/0.036647/3/blue!60!black,
    {Low-stakes/formative}/-0.005482/2/red!65!black,
    {Course navigation}/-0.044362/1/red!65!black,
    {Content/resource viewing}/-0.100519/0/red!65!black} {
    \pgfmathsetmacro{\barend}{4.80 + 15*\coefficient}
    \fill[\barcolor]
      (4.80,{\row-0.18}) rectangle
      (\barend,{\row+0.18});
    \node[anchor=east] at (2.85,\row) {\feature};
    \node[anchor=west] at (8.75,\row)
      {\pgfmathprintnumber[fixed,precision=6]{\coefficient}};
  }

  \draw[gray!60] (3.30,-0.6) -- (8.55,-0.6);

  \foreach \position/\ticklabel in {
    3.30/$-0.10$,
    4.05/$-0.05$,
    4.80/$0$,
    5.55/$0.05$,
    6.30/$0.10$,
    7.05/$0.15$,
    7.80/$0.20$,
    8.55/$0.25$
  } {
    \draw[gray!60] (\position,-0.6) -- (\position,-0.72);
    \node[anchor=north,font=\tiny] at (\position,-0.8) {\ticklabel};
  }

  \node[anchor=north] at (5.925,-1.35)
    {LASSO-regression coefficient};
\end{tikzpicture}
\caption{Coefficients of the fitted LASSO regressor. High-stakes assessments are excluded from the model through the penalty, coherently with the $\approx 0$ coefficient obtained in the classification task by the logistic classifier.}
\label{fig:lasso_coefficients}
\end{figure}

The prediction of examination grades from Moodle activity results to be a more challenging task than distinguishing between pass and fail outcomes. Table~\ref{tab:regression_results} reports the held-out performance of the three models whose hyperparameters were selected by five-fold cross-validation. All three explain only a modest proportion of the variation in grades. LASSO obtains a test $R^2$ of 0.069, an RMSE of 0.954, and an MAE of 0.720. Its performance is virtually identical to that of ordinary linear regression ($R^2=0.069$, RMSE $=0.954$, and MAE $=0.720$), indicating that regularization with $\lambda_{\mathrm{best}}=0.0049$ does not improve prediction over the unpenalized baseline. Coefficients of the fitted LASSO regressor are reported in Figure \ref{fig:lasso_coefficients}.

\begin{table}[H]
\centering
\begin{tabular}{lccc}
Model & Test $R^2$ & RMSE & MAE \\
\midrule
LASSO ($\lambda_{\mathrm{best}}=0.0049$) & 0.069 & 0.954 & 0.720 \\
Random Forest (CV) & 0.159 & 0.907 & 0.692 \\
XGBoost (CV) & 0.125 & 0.925 & 0.707 \\
\bottomrule
\end{tabular}
\caption{Held-out regression performance for first-interval grades, without SMOTE. The table includes only models with cross-validation-based hyperparameter selection. RMSE and MAE are expressed in grade points.}
\label{tab:regression_results}
\end{table}

The tree-based models benefit more clearly from hyperparameter tuning. 
For Random Forest, cross-validation selects 500 trees, \texttt{max\_depth}=10, and \texttt{max\_features}=2. For XGBoost, the selected configuration uses 300 trees, \texttt{max\_depth}=3, \texttt{learning\_rate}=0.01
.
The tuned Random Forest provides the strongest held-out performance, with $R^2=0.159$, RMSE $=0.907$, and MAE $=0.692$. By comparison, the untuned Random Forest obtains $R^2=0.101$, RMSE $=0.938$, and MAE $=0.706$. Cross-validation therefore improves both the proportion of explained variance and the magnitude of the prediction errors. The effect of tuning is even more pronounced for XGBoost. The untuned model obtains a negative test $R^2$ ($-0.005$), with RMSE $=0.991$ and MAE $=0.754$, indicating performance below a prediction based on the mean grade. After cross-validation over a broader hyperparameter grid, XGBoost reaches $R^2=0.125$, RMSE $=0.925$, and MAE $=0.707$. Despite this substantial improvement, tuned Random Forest remains the strongest model across all three test metrics. Anyhow, its modest $R^2$, below 0.16, suggests that aggregated Moodle engagement profiles provide only a partial basis for predicting individual grades.
The comparison between training and test performance indicates residual overfitting in both tuned ensembles. Random Forest (CV) reaches a training $R^2$ of 0.513, compared with 0.159 on the test set. XGBoost (CV) exhibits a smaller gap, with training and test $R^2$ values of 0.213 and 0.125, respectively. Overfitting remains a problem in the regression task for the ensemble models, as a substantial generalization gap remains. 

\begin{figure}[htbp]
\centering
\begin{tikzpicture}[x=21cm,y=0.65cm,font=\small]
  \foreach \tick in {0.1,0.2,0.3} {
    \draw[gray!20] (\tick,-0.5) -- (\tick,11.4);
  }
  \draw[gray!60] (0,-0.5) -- (0,11.4);
  \node[anchor=west,font=\small\bfseries] at (0,12) {Random Forest};
  \foreach \feature/\score/\row in {
    {Content/resource viewing}/0.197/11,
    {Activity span}/0.183/10,
    {Collaboration and communication}/0.162/9,
    {Course navigation}/0.155/8,
    {Distinct active days}/0.153/7} {
    \fill[blue!60!black] (0,{\row-0.18}) rectangle (\score,{\row+0.18});
    \node[anchor=east,align=right,text width=5.8cm,xshift=-4pt] at (0,\row) {\feature};
    \node[anchor=west,xshift=3pt] at (\score,\row) {\score};
  }
  \node[anchor=west,font=\small\bfseries] at (0,6) {XGBoost (CV)};
  \foreach \feature/\score/\row in {
    {Activity span}/0.187/5,
    {Distinct active days}/0.156/4,
    {Collaboration and communication}/0.135/3,
    {Content/resource viewing}/0.128/2,
    {High-stakes assessments}/0.124/1} {
    \fill[orange!85!black] (0,{\row-0.18}) rectangle (\score,{\row+0.18});
    \node[anchor=east,align=right,text width=5.8cm,xshift=-4pt] at (0,\row) {\feature};
    \node[anchor=west,xshift=3pt] at (\score,\row) {\score};
  }
  \draw[gray!60] (0,-0.6) -- (0.3,-0.6);
  \foreach \tick/\ticklabel in {0/0.0,0.1/0.1,0.2/0.2,0.3/0.3} {
    \draw[gray!60] (\tick,-0.6) -- (\tick,-0.72);
    \node[anchor=north] at (\tick,-0.8) {\ticklabel};
  }
  \node[anchor=north] at (0.15,-1.35) {Feature importance};
\end{tikzpicture}
\caption{The five highest-ranked predictors in the baseline Random Forest and tuned XGBoost regressors. Values are model-specific feature-importance scores and should be interpreted within each model rather than as directly comparable effect sizes.}
\label{fig:regression_feature_importance}
\end{figure}
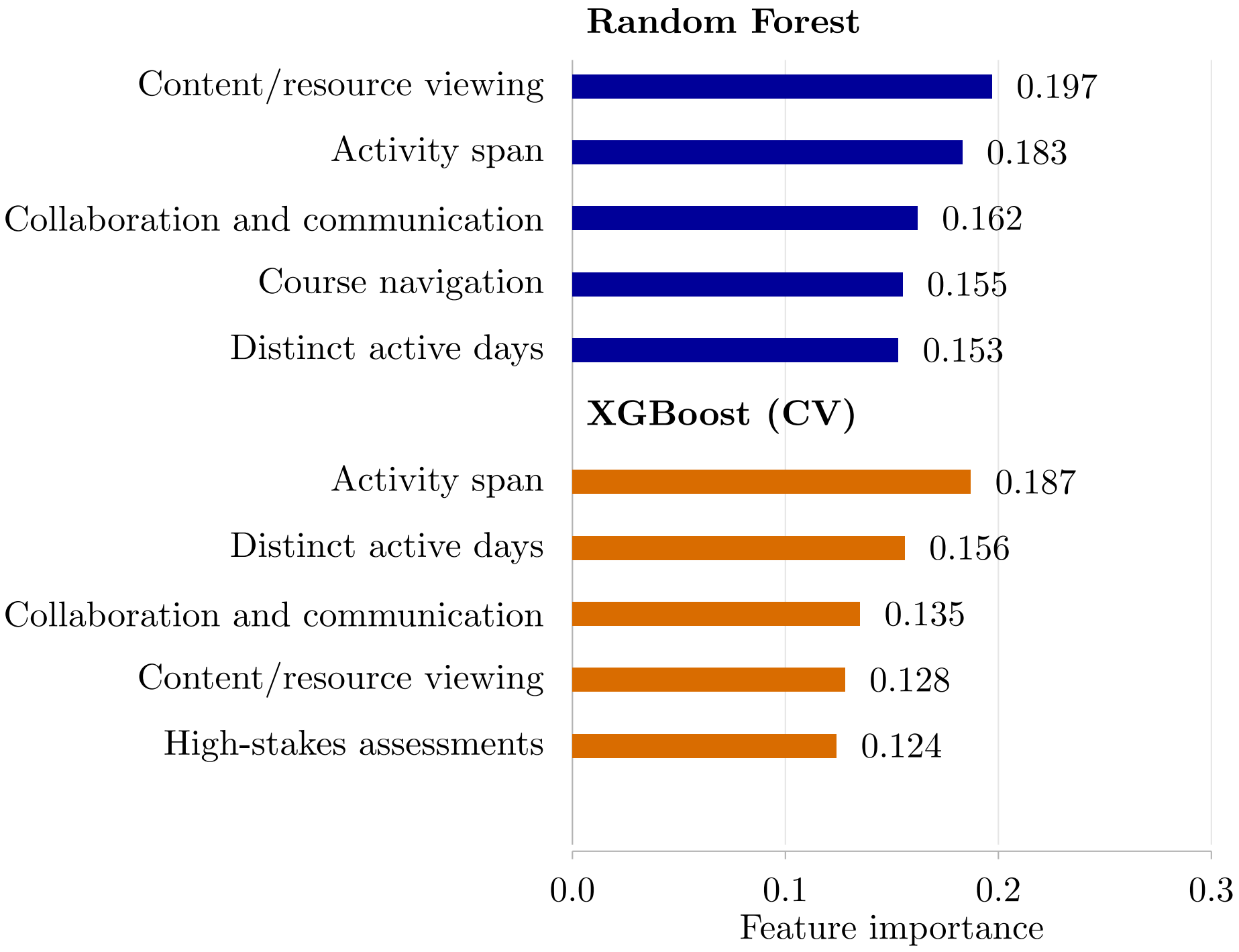

Figure~\ref{fig:regression_feature_importance} compares the leading predictors in the Random Forest and tuned XGBoost regressors. Both models emphasize temporal engagement, resource viewing, and communication. Random Forest assigns its largest importance to content/resource viewing and activity span, whereas XGBoost ranks activity span and distinct active days highest. The agreement across models suggests that the timing and continuity of engagement are more informative for grade prediction than any single assessment category, although the modest test $R^2$ values indicate that these associations have limited predictive strength.

\subsection{Unsupervised Learning Results}
\label{sec:unsupervised_results}

The unsupervised analysis explores latent structures in engagement profiles. Clustering is performed on the eight standardized engagement features, with grades excluded from the construction of the groups. Academic performance is subsequently compared across clusters, allowing the analysis to assess engagement-outcome associations without using examination results to determine cluster membership. The relationship between the emerging profiles and the corresponding outcomes is tested, particularly
examining whether and how differences in engagement define distinct groups of academic outcomes. The evidence remains exploratory, however, because 
the subjects of analysis are \pMS instances which could refer to the same student in different settings, as already highlighted. Therefore, the analysis focuses on behavioral traits and not on profiles of individuals.

As a first step, the number of clusters hyperparameter is assessed for the different techniques.
For K-Means, silhouette analysis supports a two-cluster solution, with a score of approximately 0.50, the highest among the tested values $K=2,\ldots,7$. The within-cluster sum of squares decreases progressively without a sharply defined elbow. Support for two clusters is not uniform across methods: K-Medoids attains a higher silhouette score at $K=3$ than at $K=2$ (0.518 versus 0.452). For hierarchical clustering, both choices of $K=2,3$ provide very similar values: 0.504 against 0.502.
Henceforth, $K=2$ is chosen based on the tuning results and the pass-fail interpretation to be tested. Accordingly, the two-cluster K-Means partition is chosen as benchmark to provide an exploratory summary of engagement heterogeneity in the dataset. 

The resulting partition is comprised of a smaller, more active group of 300 observations (Cluster~0) and a larger group of 1635 observations (Cluster~1). Mean assignment/submission activity is higher in Cluster~0 (18.57 versus 9.49), as are collaboration and communication (219.26 versus 27.17) and content/resource viewing (221.53 versus 88.80). The contrast therefore encompasses several forms of engagement rather than a single activity category.
The more active cluster also exhibits higher average academic performance (Table~\ref{tab:cluster_performance}). Cluster~0 has a mean grade of 5.06 and a pass rate of 94.33\%, compared with 4.68 and 86.73\% in Cluster~1. These differences correspond to 0.3793 grade points and approximately 7.60 percentage points in the pass rate. However, both clusters have a median grade of 5.0, with greater grade dispersion in Cluster~1 due to outlier presence. The association between engagement and performance thus concerns small differences in average outcomes, rather than a complete separation of achievement levels, but still showcases distinct distributional characteristics among clusters.

\begin{table}[ht]
\centering
\begin{tabular}{lccccc}
\toprule
Cluster & Mean & Median & Std. Dev. & Observations & Pass Rate (\%) \\
\midrule
0 & 5.06 & 5.0 & 0.77 & 300 & 94.33 \\
1 & 4.68 & 5.0 & 1.04 & 1635 & 86.73 \\
\bottomrule
\end{tabular}
\caption{Academic performance by K-Means engagement cluster. Counts refer to student-module-semester observations; passing corresponds to a grade of at least 4. Grades were not used to determine cluster membership.}
\label{tab:cluster_performance}
\end{table}

\begin{figure}[htbp]
\centering
\begin{subfigure}[t]{0.49\linewidth}
\centering
\begin{minipage}[c][8.2cm][c]{\linewidth}
\centering
\resizebox{\linewidth}{!}{%
\begin{tikzpicture}[scale=1.05,font=\small]
  \foreach \radius in {1,2,3,4} {
    \draw[gray!25]
      (90:\radius) -- (45:\radius) -- (0:\radius) -- (-45:\radius) --
      (-90:\radius) -- (-135:\radius) -- (180:\radius) -- (135:\radius) -- cycle;
  }

  \foreach \angle in {90,45,0,-45,-90,-135,180,135} {
    \draw[gray!45] (0,0) -- (\angle:4);
  }

  \draw[blue!70!black,very thick,fill=blue!35,fill opacity=0.25]
    (90:4.000) -- (45:4.000) -- (0:4.000) -- (-45:4.000) --
    (-90:4.000) -- (-135:4.000) -- (180:4.000) -- (135:4.000) -- cycle;

  \draw[orange!85!black,very thick,fill=orange!45,fill opacity=0.30]
    (90:2.044) -- (45:0.496) -- (0:1.603) -- (-45:1.203) --
    (-90:0.657) -- (-135:0.460) -- (180:3.210) -- (135:1.530) -- cycle;

  \node[align=center] at (90:4.75)
    {Assignment\\[-1pt]{\scriptsize 18.57 / 9.49}};
  \node[align=left,anchor=west] at (45:4.55)
    {Collaboration\\[-1pt]{\scriptsize 219.26 / 27.17}};
  \node[align=left,anchor=west] at (0:4.45)
    {Content viewing\\[-1pt]{\scriptsize 221.53 / 88.80}};
  \node[align=left,anchor=west] at (-45:4.55)
    {Course navigation\\[-1pt]{\scriptsize 307.92 / 92.58}};
  \node[align=center] at (-90:4.75)
    {High-stakes\\[-1pt]{\scriptsize 64.14 / 10.53}};
  \node[align=right,anchor=east] at (-135:4.55)
    {Low-stakes\\[-1pt]{\scriptsize 4.70 / 0.54}};
  \node[align=right,anchor=east] at (180:4.45)
    {Activity span\\[-1pt]{\scriptsize 177.59 / 142.52}};
  \node[align=right,anchor=east] at (135:4.55)
    {Distinct active days\\[-1pt]{\scriptsize 76.07 / 29.09}};

\end{tikzpicture}%
}
\end{minipage}
\vspace*{-7ex}
\caption{Normalized mean engagement profiles. Blue represents Cluster~0 ($n=300$) and orange represents Cluster~1 ($n=1{,}635$). Each axis is scaled by the larger cluster mean; printed values are the unscaled Cluster~0/Cluster~1 means.}
\label{fig:kmeans_cluster_profiles}
\end{subfigure}\hfill
\begin{subfigure}[t]{0.49\linewidth}
\centering
\begin{minipage}[c][8.2cm][c]{\linewidth}
\centering
\includegraphics[width=\linewidth]{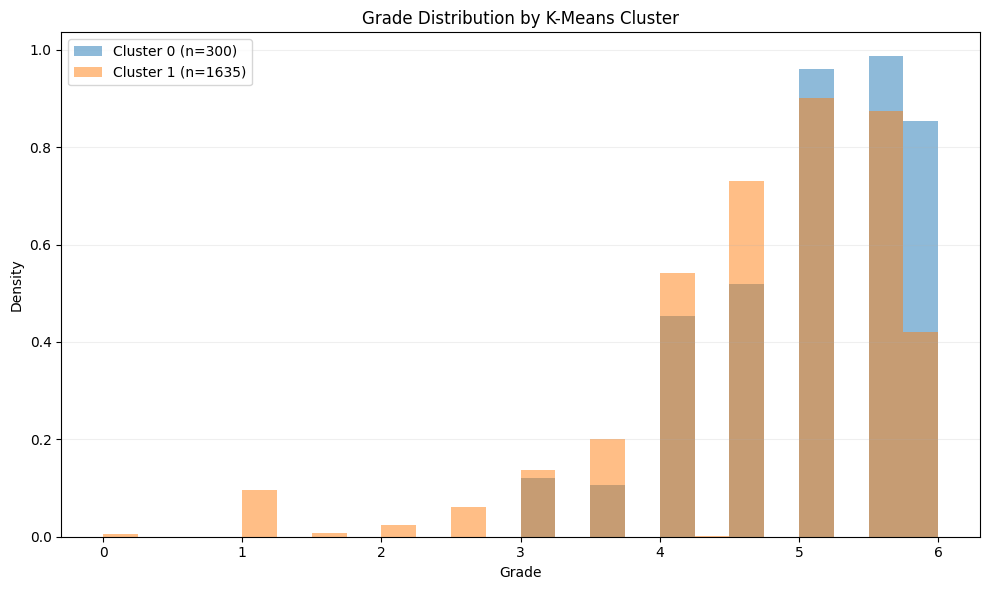}
\end{minipage}
\vspace*{-7ex}
\caption{Empirical grade distributions by cluster. Cluster~0 is concentrated at higher grades, whereas Cluster~1 covers a broader range and includes more low-grade observations.}
\label{fig:kmeans_cluster_grades}
\end{subfigure}

\caption{Behavioral engagement profiles and academic-outcome distributions for the two-cluster K-Means solution.}
\label{fig:kmeans_cluster_summary}
\end{figure}

To further test the discrepancies between distributions, statistical tests are performed. Indeed, the grade distributions are found to be significantly different according to the Kolmogorov-Smirnov test ($D=0.1514$, $p<0.001$) and the two-sided Mann-Whitney test ($U=297030.5$, $p<0.001$). These results confirm the existence of different outcome distributions tied to engagement profile clusters, despite similar cluster-specific outcome statistics. As a consequence, large scale distributional patterns associated with different engagement clusters can be identified but the individual relationship between single engagement pattern and the pass/fail outcome cannot be resolved. Figure~\ref{fig:kmeans_cluster_summary} jointly illustrates the differences in behavioral engagement profiles and the corresponding overlap in grade distributions.

Taken together, the clustering results indicate that higher engagement across several activity dimensions is associated at a large scale with a slightly higher mean grade and pass rate. Nevertheless, both the similarity of outcome statistics evaluated cluser-wise and the predominance of passing outcomes in both clusters preclude an interpretation of the partition as directly separating at-risk and successful students by their profiles. 
Behavioral clustering therefore provides a complementary description of engagement heterogeneity whose relevance is not directly associated with individual intervention.

\section{Conclusions}
\label{sec:conclusions}
This study examined the relationship between Moodle engagement and academic performance at FernUni Schweiz, combining supervised
prediction 
of exam outcomes with an unsupervised search for latent engagement profiles. Across both strands of the analysis, the results converge on a single overarching message: behavioral and temporal engagement traces carry a real, statistically detectable signal about academic performance at the population level, but this signal is too weak and entangled with model-specific trade-offs to support reliable prediction or risk assessment at the level of the individual student, instead providing for a predictive modeling baseline for the specific cohort.

For the classification task, the models reproduce a trade-off between sensitivity and overall accuracy. Logistic regression attains the highest recall for the fail class (0.70) and the best ROC-AUC (0.687), but at the price of the lowest overall accuracy (0.620) among the models considered. The tree-based ensembles invert this balance: tuned Random Forest and XGBoost reach accuracies of 0.809 and 0.824 respectively, yet recover only 28\% and 30\% of failing students.  
Both ensembles also show pronounced overfitting, with much higher training accuracy and ROC-AUC values than test, indicating that additional model flexibility mainly fits noise in the training data rather than recovering further structure that generalizes.

Grade regression proved even more challenging. Linear and LASSO regression explain very little of the variance in final grades ($R^2 \approx$ 0.069), confirming that the relationship between engagement and grades is not well approximated by additive linear effects. Tree-based regressors improve on this, but only modestly. As in the classification task, tuning narrows but does not close a substantial train-test gap (training $R^2$ of 0.513 versus a test $R^2$ of 0.159 for Random Forest). 
Despite the differences between model families, a consistent pattern emerges from the fitted coefficients and feature importances: temporal descriptors, namely the span and regularity of platform use, together with collaboration and assignment-related activity, recur among the most informative predictors across most of the fitted models, for both classification and regression.

The unsupervised analysis offers a complementary, population-level view. The choice of two clusters was not unanimous across clustering families and validation indices,
but $K = 2$ was retained for its interpretability under the pass/fail framing central to this work. The resulting K-Means partition separates a smaller, broadly more engaged group (Cluster 0, n = 300) from a larger, less engaged majority (Cluster 1, n = 1635), with the former showing higher engagement across nearly every behavioral dimension rather than in a single activity type. This more active cluster also shows a slightly higher mean grade (5.06 versus 4.68) and pass rate (94.33\% versus 86.73\%). This small difference is however the result of a statistically significant distributional separation between cluster, confirmed by both the Kolmogorov–Smirnov and Mann–Whitney tests ($p< 0.001$ in both cases).  The clustering therefore identifies a behavioral distinction in the population, associated with a real but small shift in the distribution of outcomes. Yet, as the practical size of this difference is modest and both clusters share the same median grade of 5.0, two cleanly separable groups of at-risk and successful students are not attainable.

Taken together, these findings indicate that the available Moodle-derived variables are informative but hardly sufficient on their own for reliable individual-level prediction or risk classification. Activity counts and temporal summaries capture recorded engagement with the platform, but not prior knowledge, comprehension, motivation, or study conducted outside Moodle. Thus, similar behavioral profiles can correspond to substantively different learning situations: low recorded activity, for instance, may equally reflect insufficient preparation or an effective, largely self-directed study strategy bypassing the platform. This ambiguity, rather than specific modeling choices, appears to be the main factor limiting predictive performance across both the supervised and unsupervised analyses.

This work is accordingly best understood as a benchmark data-driven investigation of a specific dataset, 
rather than as a deployable, general early-warning system in its current form. It offers a comprehensive account of the trade-offs involved, that works on LMS-based risk prediction should anticipate: between sensitivity and accuracy in classification; between flexibility and overfitting in regression; between population-level significance and individual-level resolution in clustering. Future directions may involve the incorporation of prior knowledge in the mathematical specification of the models \cite{galvani2021, quetti2025bayesian}, including academic attainment, results from formative assessments available ahead of the prediction window, and course-level context
. Another improvement worthy of consideration is to gather richer descriptions of individual students, including, where ethically and practically appropriate, cognitive, motivational, or socio-demographic information that go beyond what can be inferred from platform interaction logs alone. Overall, Moodle traces prove valuable for describing and differentiating engagement patterns at the population level, but the present results do not support their individual use alone for reliable individual academic risk assessment that goes beyond dataset-specific modeling, in a data-driven paradigm.

\section*{Acknowledgements}
The authors acknowledge FernUni Schweiz for providing the Moodle records for the paper.
F.M.Q.\ acknowledges RES for the Ph.D.\ scholarship award.

\section*{Author contributions} A.M.M.\ and F.M.Q.\ contributed equally to this work, performing the analyses, writing the original version of the draft and revising it. S.F., R.K.\ and N.R.\ supervised the work.

\section*{Data and code availability}
The data supporting the findings of this study are fully anonymized. However, due to ethical and privacy restrictions regarding participant consent, the datasets cannot be shared publicly or made available upon request.


\bibliographystyle{abbrv}
\bibliography{references}

\end{document}